\documentclass[aps,prl,reprint,superscriptaddress,amsmath,amssymb,nofootinbib]{revtex4-2}
\usepackage[T1]{fontenc}
\usepackage[utf8]{inputenc}
\usepackage{newtxtext}
\usepackage{newtxmath}
\usepackage{graphicx}
\providecommand{\mathscr}{\mathcal}
\usepackage{bm}
\usepackage{booktabs}
\usepackage{microtype}
\usepackage[unicode,hidelinks,bookmarksnumbered=true,bookmarksopen=true,bookmarksopenlevel=1]{hyperref}
\newcommand{\papertitle}{Field Redefinitions and Equal-Time Obstructions in Inflationary Loops}
\hypersetup{pdftitle={\papertitle},pdfauthor={Cheng-Jun Fang and Zong-Kuan Guo}}
\newcommand{\dd}{\mathrm{d}}
\newcommand{\Rea}{\operatorname{Re}}
\newcommand{\Ima}{\operatorname{Im}}
\newcommand{\Rext}{\mathcal R_p}
\newcommand{\Ilog}{I_{\log}}
\newcommand{\Bker}{\mathscr B}
\newcommand{\vph}{\mathcal V}

\newcommand{\eqUV}{\mathrel{\overset{\mathrm{UV}}{=}}}
\newcommand{\arx}[1]{\href{https://arxiv.org/abs/#1}{arXiv:#1}}
\newcommand{\slink}[1]{\hyperlink{sec-#1}{#1}}
\newcommand{\SM}[1]{SM~Sec.~\slink{#1}}
\newcommand{\SMs}[1]{SM~Secs.~#1}
\newcommand{\EM}[1]{End Matter~\hyperlink{em-#1}{#1}}
\newcommand{\heading}[2]{\par\phantomsection\pdfbookmark[1]{#2}{topic-#1}\noindent\textit{#2.---}\ignorespaces}
\newcommand{\emheading}[2]{\par\hypertarget{em-#1}{}\pdfbookmark[2]{#1. #2}{topic-em-#1}\noindent\textit{#1. #2.---}\ignorespaces}
\newcommand{\eqtag}[1]{\tag{#1}\label{m:#1}}
\newcommand{\Eq}[1]{Eq.~\eqref{m:#1}}
\newcommand{\eq}[1]{\eqref{m:#1}}
\begin{document}
\title{\papertitle}
\author{Cheng-Jun Fang}
\email{fangchengjun@itp.ac.cn}
\affiliation{Institute of Theoretical Physics, Chinese Academy of Sciences,
P.O. Box 2735, Beijing 100190, China}
\affiliation{School of Physical Sciences, University of Chinese Academy of Sciences,
No. 19A Yuquan Road, Beijing 100049, China}
\author{Zong-Kuan Guo}
\email{guozk@itp.ac.cn}
\affiliation{Institute of Theoretical Physics, Chinese Academy of Sciences,
P.O. Box 2735, Beijing 100190, China}
\affiliation{School of Physical Sciences, University of Chinese Academy of Sciences,
No. 19A Yuquan Road, Beijing 100049, China}
\affiliation{School of Fundamental Physics and Mathematical Sciences,
Hangzhou Institute for Advanced Study, University of Chinese Academy of Sciences,
Hangzhou 310024, China}
\begin{abstract}
Different fields describe the same inflationary perturbations, yet their loop spectra can differ in ultraviolet structure and in the counterterms they require. We show how to match one-loop predictions for two nonlinearly related fields. For smooth features in the decoupling limit of canonical single-field inflation, we compare the inflaton fluctuation on flat slices with the Goldstone clock of the effective field theory. Two obstacles arise. During evolution, imposing zero mean separately selects backgrounds with different velocities, requiring an extra kinetic counterterm for the clock at finite momentum. On the observation slice, a changing velocity can produce an equal-time $r^{-4}$ contact singularity in a nonlinear variable. Its coefficient is determined by the covariant Hessian in field space. By averaging each insertion in time, matching the operators, and removing the evolution within the window, we recover a unique, window-independent canonical spectrum from clock correlators. This equivalence lets us use the simpler canonical dynamics to study ultra-slow roll. For the sharpest transitions we consider, the one-loop correction is $8.5\%$ of tree level at the first tree peak. Near the loop peak at shorter wavelengths it reaches $120\%$ of the tree value at the same momentum.
\end{abstract}
\maketitle

\heading{intro}{Introduction}
A physical prediction should be independent of the field used to calculate it~\cite{r37}. How do different descriptions of inflationary perturbations yield the same prediction at loop order? We usually absorb the spatially uniform mean into the background at each time, then relate equal-time correlators of the remaining fluctuations to observations.

In the decoupling limit of canonical single-field inflation, the inflaton fluctuation $\delta\phi$ on flat slices and the Goldstone clock $\pi$ of the effective field theory (EFT) describe the same dynamics~\cite{r31,r32}. The clock measures local advances and delays along the background trajectory. At constant velocity, equal advances and delays give opposite field displacements. Imposing zero mean on either variable selects the same background. When the velocity changes, a time shift of zero mean can give a nonzero mean displacement. A final linear conversion can miss this difference even after the velocity settles.

Predictions for primordial black holes and scalar-induced gravitational waves require the finite-momentum spectrum of short modes amplified by a transient departure from slow roll~\cite{r1,ngA,ngB,kyC}. Calculations in comoving gauge~\cite{r3,r4,r5}, flat gauge~\cite{r6,r7,r8}, the Goldstone EFT~\cite{r9,r10,r11,r12}, and path-integral or separate-universe approaches~\cite{r13,r14,r15} differ in the size, late-time evolution, and finite parts of the correction~\cite{r3,r6,r18,r22,r23,r24,r25,r27}. A comparison requires identifying what each absorbs into the background and which correlator it predicts.

Previous work addressed one-loop renormalization of $\delta\phi$~\cite{r7,r28,r29,r30} and backreaction~\cite{r8,r21,b2,b19}. EFT studies examined renormalization and superhorizon freezing of the curvature spectrum on nearly scale-invariant backgrounds~\cite{r34,r35}. The nonlinear clock transformation explains the leading adiabatic soft limit~\cite{r32}. For features, Ref.~\cite{r36} selected finite-momentum diagrams using a hierarchy of background derivatives. How the renormalized spectra match for modes evolving through the feature remains open.

We match the two descriptions for arbitrary smooth features within the EFT. A kinetic counterterm compensates for the velocity difference. Its contribution vanishes in the leading soft limit, and canonical normalization fixes its finite part. At observation, a changing velocity produces an equal-time contact divergence in the clock spectrum~\cite{r37,r38,r39}. The late-time and equal-time limits need not commute. Matching both insertions and removing evolution within the time window recovers the canonical spectrum at finite time. We use the simpler canonical dynamics to test perturbation theory through ultra-slow roll. For the sharpest transitions the correction is below $10\%$ of tree level at the first tree peak yet exceeds tree level near the loop peak at shorter wavelengths.

\heading{bulk}{Zero means and bulk counterterms at finite momentum}
At leading order in the decoupling limit we neglect the slow variation of the Hubble rate $H$ and retain any smooth evolution of $\Pi=\dot{\bar\phi}>0$. Including the potential counterterm, the flat-slice action is~\cite{r7,r28,r29}
\begin{equation*}
\begin{aligned}
S_{\phi,R+\mathrm{ct}}={}&\int dt\,d^3x\,a^3
\bigg\{\frac{(\Pi+\delta\dot\phi)^2}{2}
-\frac{(\partial_i\delta\phi)^2}{2a^2}\\
&-V_R(\bar\phi+\delta\phi)
-\delta V_\phi(\bar\phi+\delta\phi)\bigg\}.
\end{aligned}\eqtag{1}
\end{equation*}
We use the same regulator in both descriptions. Imposing $\langle\delta\phi\rangle=0$ throughout fixes $\delta V_\phi^\prime(\bar\phi(t))$. Differentiating along the monotonic trajectory fixes $\delta V_\phi^{\prime\prime}$, canceling the local one-loop bulk divergences. The remaining quadratic divergence comes from a total derivative in the integrand with respect to loop momentum $k$. Denote its boundary contribution by $B_\phi$ [\Eq{B3}].

Define $\pi$ by $\phi(t,\mathbf x)=\bar\phi(t+\pi(t,\mathbf x))$, and set $A=\Pi^2/2$, $\alpha=\dot A/A$. At fixed $t$, $\delta\phi$ is the signed field-space distance in the metric $g_{\pi\pi}=2A(t+\pi)$,
\begin{equation*}
\begin{aligned}
\delta\phi&=\bar\phi(t+\pi)-\bar\phi(t)=\int_0^\pi dv\,\sqrt{2A(t+v)}\\
&=\Pi\bigg[\pi+\frac{\alpha}{4}\pi^2+
  \bigg(\frac{\dot\alpha}{12}+\frac{\alpha^2}{24}\bigg)\pi^3+\cdots\bigg].
\end{aligned}\eqtag{2}
\end{equation*}
Substituting \Eq{2} into \Eq{1}, using the background equation, and separating background terms and the time boundary $S_\partial$ gives
\begin{equation*}
\begin{aligned}
S_{\pi,R+\mathrm{ct}}=\int dt\,d^3x\,a^3
\bigg\{&A(t+\pi)\bigg[\dot\pi^2-\frac{(\partial_i\pi)^2}{a^2}\bigg]\\
&-\delta V_\phi\big(\bar\phi(t+\pi)\big)\bigg\}.
\end{aligned}\eqtag{3}
\end{equation*}
This all-orders clock action~\cite{r31,r32,r11,r12} retains the full amplitude and time dependence of the feature. For time boundaries see Refs.~\cite{r41,r42,r44,b9} and for external operators Refs.~\cite{r37,r43}.

\begin{figure}[!htbp]
\includegraphics[width=\columnwidth]{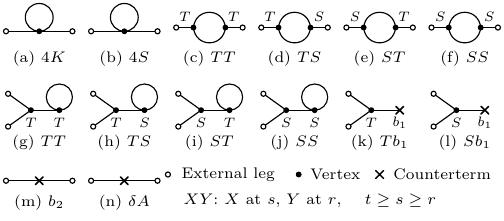}
\caption{Clock diagrams. Rows show quartic and paired cubic vertices, tadpoles and linear counterterms, and potential and kinetic counterterms. $T,S$ denote time and spatial derivatives, later vertex first. $4K$ includes the Legendre-transform contact term.}
\label{fig:loops}
\end{figure}

Fix $A(t)$ and impose $\langle\pi\rangle=0$ throughout. The potential counterterm depends on $t+\pi$, so $a^3(b_1\pi+b_2\pi^2+\cdots)$ has $b_2=\dot b_1/2$. At finite comoving momentum $p$ define $\langle\pi_{\mathbf p}\pi_{\mathbf p^{\prime}}\rangle_c=(2\pi)^3\delta^{(3)}(\mathbf p+\mathbf p^{\prime})P_\pi(p,t)$ with the regulator in place. Figure~\ref{fig:loops} gives the complete one-loop in-in expansion~\cite{r42,r45,r51} (Supplemental Material~\cite{SMnote}, SM Sec.~\slink{A}).

For an adiabatic mode frozen before the feature~\cite{r47}, the sum of loops and potential counterterms relative to tree level reduces at order $p^0$ to an integral of a total $k$ derivative~\cite{r32}. We denote the corresponding regulator-dependent quadratic boundary term at finite $p$ by $B_\pi$~\cite{r29} [\Eq{A3}].

Diagram $4K$ illustrates what this limit misses. Attaching both $\dot\pi$ factors in the Hamiltonian density $\mathcal H_{4,K}=\tfrac12 a^3A(\alpha^2-\dot\alpha)\pi^2\dot\pi^2$ to external lines leaves the ultraviolet (UV) divergent contraction $\langle\pi^2\rangle$ (\SMs{\slink{A.4} and \slink{B.3}}). This term vanishes for frozen modes but contributes for evolving modes.

Combine $T$ and $S$ at each cubic vertex. Set $C=a^3 A$, $q=|\mathbf p-\mathbf k|$. The free equation $\partial_s(C\dot f_\ell)=-C\ell^2 f_\ell/a^2$ gives
\begin{equation*}
\begin{aligned}
&\underbrace{-2C\alpha(\dot f_p\dot f_k f_q+\dot f_p f_k\dot f_q+f_p\dot f_k\dot f_q)}_{T}\\
&\quad+\underbrace{(C\alpha/a^2)(p^2+k^2+q^2)f_pf_kf_q}_{S}\\
&\qquad=-\alpha\,\partial_s[C\,\partial_s(f_pf_kf_q)] .
\end{aligned}\eqtag{4}
\end{equation*}
\begin{center}
\includegraphics[width=.94\columnwidth]{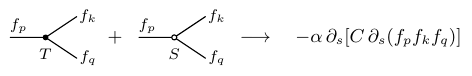}
\end{center}
Filled and open vertices denote $T$ and $S$~\cite{r32}. Both derivatives act on the product, leaving $\alpha$ outside.

With $W_p(t,s)=u_p(t)u_p^*(s)$ for the free clock mode $u_p$, set $\mathcal L_j=\partial_{t_j}(C_j\partial_{t_j})$, $C_j=C(t_j)$, $\alpha_j=\alpha(t_j)$, and $\int_{\mathbf k}=\int d^3 k/(2\pi)^3$. Applying \Eq{4} twice sums the four ordered pairs,
\begin{equation*}
\begin{aligned}
\delta P_{\rm fish}
&=2\Rea\int_{t_i}^t dt_1\int_{t_i}^{t_1}dt_2\int_{\mathbf k}
\alpha_1\alpha_2\,\mathcal L_1\mathcal L_2\Bker,\\
\Bker&=W_p(t,t_1)\big[
W_p^*(t,t_2)W_k^*(t_1,t_2)W_q^*(t_1,t_2)\\
&\hspace{39pt}-W_p(t,t_2)W_k(t_1,t_2)W_q(t_1,t_2)\big].
\end{aligned}\eqtag{5}
\end{equation*}
Integration by parts gives terms at coincident vertices and at observation, plus history integrals with derivatives acting on $\alpha_j$.

Quartic divergences cancel between loops and potential counterterms. The subscript $\mathrm{div}$ retains quadratic and logarithmic terms, $I_2=\int^\infty dk\,k$ and $\Ilog=\int^\infty dk/k$. We return to the equal-time contact term below. With the tree spectrum $P(p,t)=|u_p(t)|^2$, $F=\Ima(W_p^2)$, and $N=\Ima[(\partial_s W_p)^2]$, the sum gives (\SMs{\slink{B.5}--\slink{B.7} and \slink{C}})
\begin{equation*}
\begin{aligned}
&[\delta P_{\pi,\mathrm{loops+pot}}(p,t)]_{\rm div}\\
&\quad=B_\pi(p,t)+\int_{t_i}^{t}ds\,F\,\mathcal L_s\!\left(\frac hC\right)
 +\frac{P h(t)}{2C(t)}\\
&\quad=B_\pi(p,t)+2\int_{t_i}^{t}ds\,h(s)
 \left(N-\frac{p^2}{a^2}F\right),\\
&h(s)=\frac{a I_2}{8\pi^2}\left(\frac{\alpha^2}{2}-\dot\alpha\right)\\
&\qquad+\frac{a^3\Ilog}{16\pi^2}
 \left[Q\left(\frac{\alpha^2}{2}-\dot\alpha\right)-\alpha\dot Q\right],
\end{aligned}\eqtag{6}
\end{equation*}
where $Q=2H^2+3H\alpha/2+\dot\alpha/2+\alpha^2/4$.
Integrating twice by parts transfers $\mathcal L_s=\partial_s(C\partial_s)$ from $h/C$ to $F$. The upper limit gives $-Ph(t)/[2C(t)]$, canceling the explicit endpoint. The mode equation gives $\mathcal L_s F=2C(N-p^2F/a^2)$ [\Eq{A1}]. The surviving derivatives have the same relative weight as in the free action. For an adiabatic long mode the bulk term divided by $P$ starts at $p^2$ (\SM{C.3}). The kinetic counterterm contributes
\begin{equation*}
\begin{aligned}
S_{\delta A}&=\int dt\,d^3x\,a^3\delta A
 \left[\dot\pi^2-\frac{(\partial_i\pi)^2}{a^2}\right],\\
 \delta A&=\frac{h}{2a^3}+\delta A_{\rm fin},\\
\delta P_{\delta A}&=-4\int_{t_i}^t ds\,a^3\delta A
 \left(N-\frac{p^2}{a^2}F\right).
\end{aligned}\eqtag{7}
\end{equation*}
The divergent part $h/(2a^3)$ cancels the bulk term in \Eq{6}, leaving $B_\pi$. No new sound speed parameter is needed. When the derivative hierarchy of Ref.~\cite{r36} fails, the four omitted cubic pairs together can rival the retained quartic contribution (\SM{F}).

Kinetic renormalization originates in the background choice. With $\langle\pi\rangle=0$ the mean clock reads $t$, corresponding to $\bar\phi(t)$. Averaging the field retains the quadratic term in \Eq{2}. Before separate composite-operator subtractions,
\begin{equation*}
\begin{aligned}
{}[\langle\phi(t,\mathbf x)\rangle-\bar\phi(t)]_{\rm 1L}
 &=\langle\delta\phi\rangle_{\rm 1L}=\frac{\dot\Pi}{2}\mathcal T\\
 &=\frac{\Pi\alpha}{4}\mathcal T,\qquad
 \mathcal T=\int_{\mathbf k}|u_k(t)|^2 .
\end{aligned}\eqtag{8}
\end{equation*}
How can a field displacement change a kinetic coefficient? At linear order $\delta\phi=\Pi\pi$, so $(\delta\dot\phi)^2/2$ gives $A=\Pi^2/2$ multiplying $\dot\pi^2$. A constant displacement leaves the slopes equal. The displacement in \Eq{8} varies with time, giving the mean field a velocity $\Pi+d\langle\delta\phi\rangle_{\rm 1L}/dt$. Returning to the clock background gives
\begin{equation*}
\delta\Pi=-\frac{d}{dt}\langle\delta\phi\rangle_{\rm 1L},\qquad
\delta A_{\rm map}=\delta(\Pi^2/2)=\Pi\,\delta\Pi .
\eqtag{8a}
\end{equation*}

To test \Eq{8a}, observe at $T$ in a constant-$A$ interval after the feature, where $\delta\phi(T)=\Pi(T)\pi(T)$. Computing each spectrum with its own zero-mean condition and only potential counterterms gives
\begin{equation*}
\begin{aligned}
&\left[\delta P_{\pi,\mathrm{loops+pot}}(p,T)
 -\frac{\delta P_{\delta\phi,\mathrm{loops+pot}}(p,T)}{\Pi(T)^2}\right]_{\rm div}\\
&=B_\pi-\frac{B_\phi}{\Pi(T)^2}
 +2\int_{t_i}^T ds\,h(s)\left(N-\frac{p^2}{a^2}F\right)\\
&=4\int_{t_i}^T ds\,a^3[\delta A_{\rm map}]_{\rm div}
 \left(N-\frac{p^2}{a^2}F\right).
\end{aligned}\eqtag{8b}
\end{equation*}
The second line follows from two independent loop calculations. The last line predicts their difference from the one-point function. Inserting $\delta A_{\rm map}$ into \Eq{7} cancels it exactly. The logarithms in $\delta A_{\rm map}$ and $h/(2a^3)$ agree. For the quadratic divergence, $\delta A_{\rm map}$ also cancels the boundary difference, leaving $B_\phi/\Pi(T)^2$ in place of $B_\pi$. For the adiabatic long mode this boundary difference divided by $P$ starts at $p^2$, beyond the leading soft limit [Eqs.~\eq{B1} and \eq{B3}].

Equation~\eq{8b} compares divergences. The zero-mean condition leaves $\delta A_{\rm fin}$ undetermined. Canonical interactions contain no derivatives, so one potential absorbs all field-dependent local bulk divergences at this order~\cite{let69}. Its linear term fixes the quadratic one through $d\delta V_\phi^\prime/dt=\Pi\,\delta V_\phi^{\prime\prime}$. The kinetic counterterm starts at quadratic order and leaves the one-loop mean unchanged.

Write the kinetic term as $\tfrac{Z}{2}[(\delta\dot\phi)^2-a^{-2}(\partial_i\delta\phi)^2]$. The field strength factor $Z$ needs no divergent part~\cite{r28}. In clock variables $\dot\pi^2$ carries $Z\Pi^2/2$, yielding $\delta A_{\rm fin}=A(Z-1)+\Pi\delta\Pi_{\rm fin}$ at one loop. The normalization $Z=1$ in \Eq{1} removes only the first term. Given a common subtraction for the coincident variance, the velocity shift fixes the generally nonzero remainder [\Eq{B4}, \SM{D.4}].

Even when the velocities agree at $T$, \Eq{8b} retains their earlier difference. The kinetic counterterm compensates for this imprint of the nonattractor phase on the background definition (\EM{B}).

\heading{equal}{The equal-time obstruction and the canonical spectrum}
After the bulk subtraction in \Eq{7}, the same diagrams leave a linear divergence in addition to $B_\pi$ (\SM{B.6}),
\begin{equation*}
\begin{aligned}
\mathcal D_1(T)
 &=\frac{\alpha(T)^2}{8}
 \left[\int_{\mathbf k}|u_k(T)|^2|u_q(T)|^2\right]_{\rm UV}\\
 &=\frac{\alpha(T)^2}{256\pi^2a(T)^4 A(T)^2}\int^\infty dk .
\end{aligned}\eqtag{9}
\end{equation*}
The bulk divergence depends on the history. Here the coefficient depends only on the background at observation. Its independence of $p$ gives a contact term proportional to $\delta^3(\mathbf x-\mathbf y)$. It vanishes for $\alpha(T)=0$, but after a nonattractor phase the velocity may approach a constant without reaching it.

To trace its origin, keep the clock background of \Eq{8}, imposing only $\langle\pi\rangle=0$. Expand $\pi=\pi_1+\pi_2+\cdots$ and $\delta\phi=\phi-\bar\phi=\delta\phi_1+\delta\phi_2+\cdots$ in powers of free fluctuations. Inverting \Eq{2} with a common regulator gives
\begin{equation*}
\begin{gathered}
\pi_1=\frac{\delta\phi_1}{\Pi},\qquad
\pi_2=\frac{\delta\phi_2}{\Pi}-\frac{\alpha}{4}\pi_1^2,\qquad
\langle\pi_2\rangle=0,\\
\langle\delta\phi\rangle_{\rm 1L}=\langle\delta\phi_2\rangle
=\frac{\Pi\alpha}{4}\langle\pi_1^2\rangle
=\frac{\Pi\alpha}{4}\mathcal T .
\end{gathered}\eqtag{9a}
\end{equation*}
The one-loop spectrum is fourth order in free fields. A linear insertion paired with a cubic one sends only one line across. The two lines in \Eq{9} come from $\langle\pi_2(x)\pi_2(y)\rangle_c$. Since the canonical interactions contain no derivatives, the high-frequency two-particle amplitude of $\delta\phi_2/\Pi$ carries an extra $k^{-2}$ relative to two free modes [\Eq{C1}]. Only $-\alpha\pi_1^2/4$ produces this divergence.

In \Eq{8} this square contracts at one point. Subtracting the product of means leaves both cross contractions, $\langle\pi_1^2(x)\pi_1^2(y)\rangle_c=2\langle\pi_1(x)\pi_1(y)\rangle^2$, reproducing the coefficient $2(-\alpha/4)^2=\alpha^2/8$ in \Eq{9}. At small comoving separation $r=|\mathbf x-\mathbf y|$ the free kernel behaves as $1/(8\pi^2a^2Ar^2)$. Its square is locally nonintegrable in three dimensions (\SM{G.1}). The Wightman distribution itself may therefore have no equal-time restriction~\cite{r38,r39,let50}, a problem distinct from time-ordering contact terms~\cite{r51} and EFT matching at observation~\cite{r52}.

Yet $\delta\phi$ is itself a composite of $\pi$. Why is its spectrum free of this divergence? Insert $\delta\phi_2/\Pi=\pi_2+\alpha\pi_1^2/4$ at both ends. The last line lists the corresponding linear divergences in Fourier space in order.
\begin{equation*}
\begin{aligned}
\frac{\langle\delta\phi_2(x)\delta\phi_2(y)\rangle_c}{\Pi^2}
={}&\langle\pi_2(x)\pi_2(y)\rangle_c\\
 &+\tfrac{\alpha}{4}\langle\pi_2(x)\pi_1^2(y)\rangle_c\\
 &+\tfrac{\alpha}{4}\langle\pi_1^2(x)\pi_2(y)\rangle_c\\
 &+\tfrac{\alpha^2}{16}\langle\pi_1^2(x)\pi_1^2(y)\rangle_c,\\
\frac{[P_{\delta\phi}^{(1)}(p,T)]_{\rm lin}}{\Pi^2}
={}&\mathcal D_1-\mathcal D_1-\mathcal D_1+\mathcal D_1=0 .
\end{aligned}\eqtag{9b}
\end{equation*}
Each mixed term pairs the negative square in \Eq{9a} with the positive one in \Eq{2}. The two positive factors in the last term complete the cancellation.

We can identify this property before computing loops. A real local operator $\mathcal O(t,\pi)$ without spacetime derivatives contains $\mathcal O_{,\pi}\pi_2+\mathcal O_{,\pi\pi}\pi_1^2/2$ at second order. By \Eq{9a} its unsuppressed square carries $(\mathcal O_{,\pi\pi}-\alpha\mathcal O_{,\pi}/2)_0/2$. The two cross contractions give twice the squared free kernel times this coefficient squared. The combination in parentheses is the covariant Hessian for the metric in \Eq{2},
\begin{equation*}
\begin{aligned}
\left.\langle\mathcal O(x)\mathcal O(y)\rangle_c^{(1)}\right|_{r^{-4}}
 &=\frac{[(\nabla_\pi\nabla_\pi\mathcal O)_0]^2}{32\pi^4a^4\Pi^4r^4},\\
(\nabla_\pi\nabla_\pi\mathcal O)_0
 &=(\mathcal O_{,\pi\pi}-\Gamma^\pi_{\pi\pi}\mathcal O_{,\pi})_0\\
 &=\Pi^2(\partial_{\delta\phi}^2\mathcal O)_0 .
\end{aligned}\eqtag{10}
\end{equation*}
At $\pi=0$, the connection is $(\Gamma^\pi_{\pi\pi})_0=(\partial_\pi\ln\sqrt{g_{\pi\pi}})_0=\alpha/2$~\cite{let48,let49}. The Hessian vanishes for $\delta\phi$ and equals $-\alpha/2$ for $\pi$. Thus this contact divergence is absent if and only if the second derivative with respect to $\delta\phi$ vanishes at the background. Requiring this throughout a neighborhood selects $\mathcal O=c(t)\delta\phi+d(t)$.

Real measurements have finite time resolution. Averaging the clock before computing its connected spectrum gives a window-dependent result. The physical prediction should be independent of that choice. For a smooth real even window of compact support with rms width $\sigma$ and $\int ds\,f_\sigma(s-T)=1$, define the renormalized average
\begin{equation*}
\pi_{f,R}(\mathbf p,T)=\int ds\, f_\sigma(s-T)\,\pi_R(\mathbf p,s).
\eqtag{11}
\end{equation*}
In slow roll after the feature, take $1/\sigma$ well above $p/a$ and the background frequencies but well below the EFT cutoff.

For $k\gg p$ in \Eq{9}, the two momenta nearly cancel but their positive frequencies add. The phase is approximately $e^{-2ik[\tau(s)-\tau(s^{\prime})]}$, with $d\tau=ds/a$. Setting $s=s^{\prime}$ first erases the oscillations, so a subsequent average cannot remove the divergence. Integrating the two times independently gives complex conjugates and the leading narrow-window contribution [\Eq{D3}]
\begin{equation*}
\begin{aligned}
D_f(T)&=\frac{1}{256\pi^2}\int_0^\infty dk
 \left|\int ds\,f_\sigma(s-T)
 \frac{\alpha(s)e^{-2ik\tau(s)}}{a(s)^2 A(s)}\right|^2\\
 &=\frac{1}{512\pi}\int ds\,f_\sigma(s-T)^2
 \frac{\alpha(s)^2}{a(s)^3 A(s)^2}.
\end{aligned}\eqtag{12}
\end{equation*}
Oscillations suppress high frequencies while retaining spatial coincidence. Parseval gives the second line, finite for every admissible $\sigma>0$.

Equation~\eq{8b} assumed exactly constant final velocity. After an arbitrary smooth feature, the inflaton may reach that velocity only asymptotically. Consider a linear potential from $t_*$ onward, with slope $V_R^\prime=-3H\Pi_\infty$ and attractor velocity $\Pi_\infty>0$. The entry velocity depends on the earlier history. By \Eq{1}, $\dot\Pi=-3H(\Pi-\Pi_\infty)$, so
\begin{equation*}
\begin{gathered}
\Pi(t)-\Pi_\infty=[\Pi(t_*)-\Pi_\infty]
 \left[\frac{a(t_*)}{a(t)}\right]^3,\\
\alpha(t)=-6H\,\frac{\Pi(t)-\Pi_\infty}{\Pi(t)} .
\end{gathered}\eqtag{13}
\end{equation*}

\begin{figure*}[t]
\begin{minipage}[t]{\columnwidth}
\centering
\includegraphics[width=\linewidth]{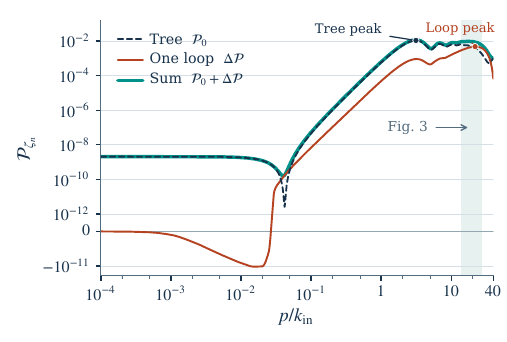}
\caption{Tree spectrum, signed one-loop correction, and sum [\Eq{E2}] for $\beta=4$. The scale is approximately linear near zero and logarithmic farther out, preserving the negative long-wavelength correction. Shading marks the range of Fig.~\ref{fig:sharp}.}
\label{fig:scan}
\end{minipage}\hfill
\begin{minipage}[t]{\columnwidth}
\centering
\includegraphics[width=\linewidth]{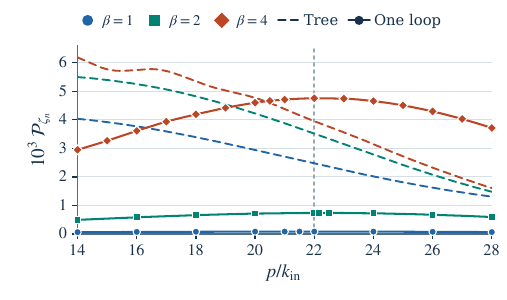}
\caption{Tree spectra (dashed) and one-loop corrections (solid with symbols) near the loop peak. Each color denotes one background. Larger $\beta$ sharpens both transitions. Symbols mark samples and the vertical line marks $p/k_{\rm in}=22$.}
\label{fig:sharp}
\end{minipage}
\end{figure*}

If $\Pi(t_*)\ne\Pi_\infty$, $\alpha$ stays nonzero at every finite time. To assess this residual acceleration, set $z=(s-T)/\sigma$ and fix $f_\sigma(s-T)=f(z)/\sigma$, with $\int dz\,f(z)=1$. At late times,
\begin{equation*}
\begin{aligned}
D_f(T)&=\frac{1}{512\pi\sigma}\int dz\,f(z)^2
 \frac{\alpha(T+\sigma z)^2}{a(T+\sigma z)^3 A(T+\sigma z)^2}\\
 &\simeq\frac{\alpha(T)^2}{512\pi a(T)^3 A(T)^2}\,
 \frac{1}{\sigma}\int dz\,f(z)^2 .
\end{aligned}\eqtag{14}
\end{equation*}
The second line uses the background at the window center. At fixed $\sigma$, $\alpha\propto a^{-3}$ and $A$ tends to a constant. Hence $D_f$ decays as $a^{-9}/\sigma$, even including evolution across the window (\SM{G.2}). At fixed $T$ the narrow-window approximation becomes exact as $\sigma\to0^+$. Since $\int dz\,f^2>0$, $D_f$ diverges as $1/\sigma$ for $\alpha(T)\ne0$.

The limits also fail to commute for the one-loop clock spectrum. At fixed width the other conversion terms decay (\EM{D}). For fixed comoving $p>0$, normalized averaging preserves the canonical amplitude as the mode freezes, $p/(aH)\to0$. Thus for $\Pi(t_*)\ne\Pi_\infty$,
\begin{equation*}
\begin{aligned}
\lim_{\sigma\to0^+}\lim_{T\to\infty}D_f(T)&=0,\\
\lim_{\sigma\to0^+}\lim_{T\to\infty} P_{\pi,f,R}^{(1)}(p,T)
 &=\lim_{T\to\infty}\frac{P_{\delta\phi,R}^{(1)}(p,T)}{\Pi(T)^2},\\
\lim_{T\to\infty}\lim_{\sigma\to0^+}D_f(T)&=+\infty,\\
\lim_{T\to\infty}\lim_{\sigma\to0^+} P_{\pi,f,R}^{(1)}(p,T)&=+\infty .
\end{aligned}\eqtag{15}
\end{equation*}
Taking the late-time limit first gives a finite, window-independent amplitude. At finite $T$ we instead apply $\delta\phi=\bar\phi(t+\pi)-\bar\phi(t)$ at both insertions, each at its own time. The unequal-time clock correlators supply the field, velocity, and source correlations needed to evolve both insertions to $T$. This removes the evolution across the window and recovers the same canonical spectrum for any window (\SMs{\slink{G.3} and \slink{G.4}}).

The late-time spectrum retains an imprint of the nonattractor phase. For slow roll interrupted by ultra-slow roll we use $\delta\phi$ to compute the spectrum of the linear curvature perturbation $\zeta_n=-H\delta\phi/\Pi$. At all momenta we provisionally set the renormalized boundary source from the soft-limit total $k$ derivative to zero (\EM{E}).

At fixed transition times and initial normalization, doubling $\beta$ in \Eq{E1} halves both transition widths. For $\beta=4$ (Fig.~\ref{fig:scan}), the correction is $8.5\%$ of tree level at the first tree peak, $p/k_{\rm in}\simeq3.15$, with $k_{\rm in}=a(0)H$ at entry into ultra-slow roll. The correction peaks near $p/k_{\rm in}=22$, exceeding the tree spectrum there.

For $\beta=1,2,4$, the loop-to-tree ratios at $p/k_{\rm in}=22$ are $3.46\%$, $21.0\%$, and $120\%$ (Fig.~\ref{fig:sharp}). From the broadest to the sharpest transition the tree spectrum here rises by about $60\%$ while the correction grows roughly 56-fold. Where the correction exceeds tree level, the sum in Fig.~\ref{fig:scan} ceases to be a reliable perturbative prediction.

\heading{discussion}{Discussion}
Converting one-loop spectra requires more than a final linear relation. The two zero-mean conditions select different background velocities, requiring a kinetic counterterm. While the velocity changes, the clock has no finite equal-time spectrum. Narrowing the window after the velocity settles and the mode freezes yields the late-time amplitude. At finite time, matching both insertions and removing the evolution across the window recovers the window-independent canonical spectrum.

Matching lets us choose the simplest field for the calculation. In clock variables the canonical kinetic term generates derivative interactions. These simplify for adiabatic modes frozen before the feature, whose derivatives are negligible. For evolving modes we lose this simplification. We therefore compute Figs.~\ref{fig:scan} and \ref{fig:sharp} with $\delta\phi$, whose interactions come solely from the potential.

Even after renormalization, the correction can be large. Sharper transitions change the effective mass squared $V_R''$ more rapidly. The cubic coupling $V_R'''$ can grow while acting for less time. The time integrals (\EM{E}) determine the correction, whose peak need not track the tree peak. In Fig.~\ref{fig:sharp} the correction near its peak grows much faster than the tree spectrum as transitions sharpen. A test at the first tree peak alone would miss the excess over tree level at shorter wavelengths.

Matching fixes the difference between loop-momentum boundaries. We set the undetermined common source to zero in these examples and will study its relation to composite-operator renormalization in future work.

The full curvature perturbation is a composite of $\delta\phi$. It requires matching beyond the linear conversion in Figs.~\ref{fig:scan} and \ref{fig:sharp}. Leaving the decoupling limit also requires gravitational constraints and nonlinear spacetime transformations between flat and comoving slices~\cite{r32,r56,b12}. Whether the renormalized curvature correlator admits an equal-time limit and whether both descriptions predict the same late-time curvature spectrum remain open.

\emph{Note added.---}In concurrent work, Braglia, C\'espedes, and Pinol~\cite{bcp} also studied the one-loop spectrum for enhanced small-scale fluctuations, including all diagrams with two cubic vertices at finite external momentum.

\begin{acknowledgments}
We thank Jason Kristiano, Jes\'us Gamb\'in Egea and Junichi Yokoyama for useful discussions.
This work is supported in part by the National Natural Science Foundation
of China (No.~12475067 and No.~12235019).
\end{acknowledgments}

\clearpage
\pdfbookmark[1]{End Matter}{endmatter}
\begin{center}\textbf{END MATTER}\end{center}
\emheading{A}{Time endpoints and momentum boundaries}
To identify the counterterm in \Eq{6}, integrate twice by parts at fixed $t$. With $\mathcal L_s W_p=-Cp^2 W_p/a^2$,
\begin{equation*}
\begin{aligned}
\int_{t_i}^t ds\, F\mathcal L_s\!\left(\frac hC\right)
 &=\left[CF\partial_s\!\left(\frac hC\right)-h\partial_s F\right]_{t_i}^t\\
 &\quad+\int_{t_i}^t ds\,\frac hC\,\mathcal L_s F,\\
\mathcal L_s F
 &=2\Ima\!\left[C(\partial_s W_p)^2+W_p\mathcal L_s W_p\right]\\
 &=2C\left(N-\frac{p^2}{a^2}F\right).
\end{aligned}\eqtag{A1}
\end{equation*}
Start in the Bunch--Davies vacuum at constant velocity, so $h=\dot h=0$. At $s=t$, $W_p=P$ and $F=0$. Differentiating before setting the times equal gives $C\partial_s\Ima W_p=1/4$ by $2C(u_p\dot u_p^*-u_p^*\dot u_p)=i$. Thus $C\partial_s F=P/2$, canceling $Ph/(2C)$ at any $p$. Derivatives on different lines give $N$, on the same line $-p^2 F/a^2$. Comparing $2h$ with $-4a^3\delta A$ in \Eq{7} fixes the bulk subtraction.

For a frozen adiabatic mode, $\Rea W_p/P=1+O(p^2)$. At order $p^0$, $\mathcal L_s\Ima W_p=0$ preserves $C\partial_s\Ima W_p=1/4$ throughout the feature (\SM{C.3}). Hence
\begin{equation*}
\begin{aligned}
\frac FP&=-\frac12\int_s^t\frac{dr}{C(r)}+O(p^2),\\
\frac{N-p^2F/a^2}{P}&=\frac{1}{2C}\mathcal L_s(F/P)=O(p^2).
\end{aligned}\eqtag{A2}
\end{equation*}
At leading order $C\partial_s(F/P)=1/2$ is constant, so the bulk term vanishes for any $h$.

The remaining soft term contains the momentum integral
$K_{\partial k}=\int dk\,\partial_k[k^3\Rea(u_k\dot u_k^*)]/(2\pi^2)$.
Since $\Rea(u_k\dot u_k^*)=\partial_s|u_k|^2/2$ and $|u_k|^2\simeq1/(4a^2Ak)$, its quadratic part is $[K_{\partial k}]_2=-(2H+\alpha)I_2/(8\pi^2a^2 A)$. The next term in brackets is $k$ independent, so no logarithm remains. Keeping $F$ at finite $p$ in Fig.~\ref{fig:loops} gives (\SMs{\slink{C.4} and \slink{D.1}})
\begin{equation*}
\begin{aligned}
B_\pi&=2\int_{t_i}^t ds\,F\left[\partial_s(C\alpha H K_{\partial k})
 +CH\dot\alpha K_{\partial k}\right]_2\\
 &=-\frac{H I_2}{4\pi^2}\int_{t_i}^t ds\,a F
 \big[H\alpha(2H+\alpha)\\
 &\hspace{112pt}+(4H+3\alpha)\dot\alpha\big].
\end{aligned}\eqtag{A3}
\end{equation*}
This regulator-dependent boundary in $k$ can survive the time integrations even for constant final velocity.

\emheading{B}{Matching the background velocities}
Going from the mean field to the clock background shifts the field by $-\Pi\alpha\mathcal T/4$ [\Eq{8}]. Differentiate each radial contribution using $k^2|u_k|^2/(2\pi^2)=k/(8\pi^2a^2A)+Q/(16\pi^2Ak)+O(k^{-3})$ (\SM{B.3}) and $\dot\Pi/\Pi=\alpha/2$. Then
\begin{equation*}
\begin{aligned}
&-\Pi\partial_t\!\left(\frac{k^2\Pi\alpha}{8\pi^2}|u_k|^2\right)
=\frac{1}{32\pi^2}\bigg[
 \left(\frac{\alpha^2}{2}-\dot\alpha\right)
 \left(\frac{2k}{a^2}+\frac{Q}{k}\right)\\
&\qquad-\frac{\alpha\dot Q}{k}\bigg]
 +\partial_k\!\left(\frac{H\alpha k^2}{16\pi^2a^2}\right)+O(k^{-3}),\\
&[\delta A_{\rm map}]_{\rm div}
 =\frac{h}{2a^3}+\frac{H\alpha I_2}{8\pi^2a^2}.
\end{aligned}\eqtag{B1}
\end{equation*}
The bracket contains the full bulk subtraction. Differentiating $a^{-2}$ gives the total $k$ derivative.

Independently compare spectra with only potential counterterms and constant velocities at both ends. Differentiate the tadpole condition $\delta V_\phi^\prime=-V_R^{\prime\prime\prime}\Pi^2\mathcal T/2$ with $\Pi^{-1}\partial_s$. In the canonical spectrum divided by $\Pi(T)^2$ the quartic diagram and counterterm multiply $a^3 F$ by
\begin{equation*}
\begin{aligned}
\Pi^2[V_R''''\Pi^2\mathcal T+2\delta V_\phi'']
 &=-\Pi V_R'''\partial_s(\Pi^2\mathcal T)\\
 &=2A\dot Q(\dot{\mathcal T}+\alpha\mathcal T).
\end{aligned}\eqtag{B2}
\end{equation*}
The derivative of $V_R'''$ cancels the quartic graph, and $Q=2H^2-V_R''$ gives $\Pi V_R'''=-\dot Q$. The cubic pair cancels the logarithm and has no quadratic divergence (\SM{D.3}). Since differentiating $1/A$ cancels $\alpha\mathcal T$, $[\dot{\mathcal T}+\alpha\mathcal T]_2=-2H[\mathcal T]_2$. Integrating and subtracting from \Eq{A3} gives
\begin{equation*}
\begin{aligned}
\frac{B_\phi}{\Pi(T)^2}
 &=-\frac{H I_2}{2\pi^2}\int_{t_i}^T ds\,a\dot Q F,\\
B_\pi-\frac{B_\phi}{\Pi(T)^2}
 &=\frac{H I_2}{4\pi^2}\int_{t_i}^T ds\,F\,\mathcal L_s\!\left(\frac{a\alpha}{C}\right)\\
 &=\frac{H I_2}{2\pi^2}\int_{t_i}^T ds\,a\alpha
 \left(N-\frac{p^2}{a^2}F\right).
\end{aligned}\eqtag{B3}
\end{equation*}
Here $2\dot Q=\ddot\alpha+(3H+\alpha)\dot\alpha$ gives $\mathcal L_s(a\alpha/C)=\partial_s\{a[\dot\alpha-(2H+\alpha)\alpha]\}$. Both endpoints in \Eq{A1} vanish for $h\to a\alpha$. Adding the bulk term yields $2h+HI_2a\alpha/(2\pi^2)=4a^3[\delta A_{\rm map}]_{\rm div}$, proving \Eq{8b} (\SM{D.5}).

For the finite part, fix a common subtraction for $\mathcal T_R=\langle[\pi_1^2]_R\rangle$. Then $\delta\Pi_{\rm fin}=-\partial_t(\Pi\alpha\mathcal T_R/4)$. With kinetic coefficient $Z/2$ for $\delta\phi$, the one-loop shift is
\begin{equation*}
\begin{aligned}
\delta A_{\rm fin}
 &=\frac{Z}{2}(\Pi+\delta\Pi_{\rm fin})^2-A
 =A(Z-1)+\Pi\delta\Pi_{\rm fin}\\
 &=A(Z-1)-\frac A2\left[\left(\dot\alpha+\frac{\alpha^2}{2}\right)
 \mathcal T_R+\alpha\dot{\mathcal T}_R\right].
\end{aligned}\eqtag{B4}
\end{equation*}
The subtraction defining $\mathcal T_R$ is independent of $Z$. For given $\mathcal T_R$, setting $Z=1$ generally leaves a finite velocity contribution.

At $Z=1$ the clock background at $t$ and the mean field at $t-\delta t$ reach the same field value, with $\delta t=\alpha\mathcal T_R/4$ by \Eq{8}. The observation slice stays fixed. Evaluating the shift at the local reading gives $t+\pi_R-\delta t(t+\pi_R)\simeq t-\delta t+(1-\dot{\delta t})\pi_R$. This shifts the argument of $A$ and rescales both derivatives in \Eq{3},
\begin{equation*}
\begin{aligned}
\delta A_{\rm fin}&=A(t-\delta t)(1-\dot{\delta t})^2-A(t)\\
 &=-\dot A\,\delta t-2A\,\dot{\delta t}
 =-\Pi\,\partial_t(\Pi\,\delta t).
\end{aligned}\eqtag{B5}
\end{equation*}
Thus $\pi_R$ enters $\delta\phi_R/\Pi$ with coefficient $\Pi(t-\delta t)(1-\dot{\delta t})/\Pi=1+\delta A_{\rm fin}/(2A)$, hence the minus sign in \Eq{D1}. The mean fixes $\delta t$. Both potential counterterms depend on $t+\pi$. This relation, together with the common initial normalization and its time derivative, fixes the linear coefficient (\SM{D.4}).

\emheading{C}{Origin of the contact divergence}
Only the first term of \Eq{9a} for $\pi_2$ propagates from an earlier interaction. At $p>0$ the source for $\delta\phi_2$ is $-V_R^{\prime\prime\prime}(\delta\phi_1)^2/2$. On dividing by $\Pi$, $\ddot\Pi+3H\dot\Pi+V_R^{\prime\prime}\Pi=0$ cancels the mass term and $2\dot\Pi/\Pi=\alpha$ shifts the friction,
\begin{equation*}
\begin{aligned}
{} &\left[\partial_s^2+(3H+\alpha)\partial_s+\frac{p^2}{a^2}\right]
 \frac{\delta\phi_{2,\mathbf p}}{\Pi}
 =\frac{\dot Q}{2}(\pi_1^2)_{\mathbf p},\\
&\frac{\delta\phi_{2,\mathbf p}(T)}{\Pi(T)}
 =-\int_{t_i}^T ds\,(\mathcal L_s\alpha)\Ima W_p(T,s)\,(\pi_1^2)_{\mathbf p}(s).
\end{aligned}\eqtag{C1}
\end{equation*}
The retarded kernel is $-4C(s)\Ima W_p(T,s)\Theta(T-s)$. We use $\mathcal L_s\alpha=2C\dot Q$ and zero initial response.

The part of $\Rea\Bker$ proportional to $\Rea(W_kW_q)$ is symmetric. Its integral in \Eq{5} is half that over the square, where the two time integrals are complex conjugates. Integrating twice by parts with $C\partial_s\Ima W_p|_{s=T}=1/4$ gives (\SM{B.6})
\begin{equation*}
\begin{aligned}
&\delta P_{\rm fish,sym}(p,T)\\
&=2\int_{\mathbf k}\left|\int_{t_i}^T ds\,\alpha\,\mathcal L_s
 [\Ima W_p(T,s)\,u_k(s)u_q(s)]\right|^2\\
&=2\int_{\mathbf k}\bigg|\frac{\alpha(T)}{4}u_k(T)u_q(T)\\
&\quad+\int_{t_i}^T ds\,(\mathcal L_s\alpha)\Ima W_p(T,s)\,u_k(s)u_q(s)
 \bigg|^2 .
\end{aligned}\eqtag{C2}
\end{equation*}
Changing both signs recovers the two-particle amplitude of $\pi_2$ from Eqs.~\eq{9a} and \eq{C1}.

For $k\gg p$, $u_ku_q=O(k^{-1})$ with phase derivative $-(k+q)/a$. Each integration by parts gains $a/(k+q)$. The first endpoints vanish since $(\mathcal L_s\alpha)_{t_i}=0$ and $\Ima W_p(T,T)=0$. The history amplitude is thus $O(k^{-3})$. With the radial measure, its square and interference decay as $k^{-4}$ and $k^{-2}$. Only the endpoint square tends to a constant [\Eq{9}]. The local square cancels for $\delta\phi_2/\Pi$ [\Eq{9b}]. For $\mathcal O$ its coefficient is half the Hessian [\Eq{10}, \SM{G.1}].

\emheading{D}{Late-time limit of the averaged spectrum}
Center both fields separately as in \EM{B}. For $\chi=\delta\phi_R/\Pi$ and $\Delta_n=\pi_n-\chi_n$, $\Delta_1=0$. Center the quadratic term in \Eq{2} and count the one-loop coefficient times $\pi_1$ as third order,
\begin{equation*}
\begin{aligned}
\Delta_2&=-\frac{\alpha}{4}\big([\pi_1^2]_R-\mathcal T_R\big),\\
\Delta_3&=-\frac{\delta A_{\rm fin}}{2A}\pi_1
 -\frac{\alpha}{4}[\pi_1\pi_2+\pi_2\pi_1]_R\\
 &\quad-\left(\frac{\dot\alpha}{12}+\frac{\alpha^2}{24}\right)[\pi_1^3]_R .
\end{aligned}\eqtag{D1}
\end{equation*}
Brackets denote a common coincident subtraction. Centering preserves cross contractions. Let $\langle XY\rangle_f$ denote the connected spectrum at $\mathbf p,-\mathbf p$ after averaging each insertion as in \Eq{11}. Then
\begin{equation*}
\begin{aligned}
P_{\pi,f,R}^{(1)}
 &=\langle\pi_2\pi_2\rangle_f+2\Rea\langle\pi_1\pi_3\rangle_f\\
 &=P_{\chi,f}^{(1)}+2\Rea\big(\langle\chi_2\Delta_2\rangle_f
 +\langle\chi_1\Delta_3\rangle_f\big)\\
 &\quad+\langle\Delta_2\Delta_2\rangle_f .
\end{aligned}\eqtag{D2}
\end{equation*}
Only the last term pairs local squares at both ends, giving
\begin{equation*}
\langle\Delta_2\Delta_2\rangle_f
 =\frac18\int_{\mathbf k}\left|\int ds\,f_\sigma(s-T)\alpha(s)u_k(s)u_q(s)\right|^2 .
\eqtag{D3}
\end{equation*}
Extending $q\simeq k$, $u_k\simeq e^{-ik\tau}/(2a\sqrt{Ak})$ to all $k>0$ gives $D_f$. In conformal time the transform acts on real $f_\sigma\alpha/(a A)$, so positive frequencies carry half the norm. Using $dk=d(2k)/2$ in Parseval gives \Eq{12}.

Fix the history, state, width, and comoving infrared cutoff. In \Eq{13}, both $\alpha$ and $\dot\alpha=-3H\alpha-\alpha^2/2$ decay as $a^{-3}$, where $a=a(T)$. Apart from two factors of $\alpha$, \Eq{D3} has a bounded low-momentum part and a UV-integrable remainder after extracting $D_f$. Substituting $\pi_2=\chi_2+\Delta_2$ in \Eq{D1} combines the $\chi_2$ terms into the tree bispectrum of $\chi$ weighted by $-\alpha/4$. Since $V_R'''=0$ on the linear potential, the earlier bispectrum remains bounded. The variance grows at most as $\int^{aH}dk/k$. With $a_*=a(t_*)$, \Eq{B4} then implies (\SM{G.2})
\begin{equation*}
\begin{aligned}
&2\Rea\big(\langle\chi_2\Delta_2\rangle_f+\langle\chi_1\Delta_3\rangle_f\big)
 =O\big(a^{-3}[1+\ln(a/a_*)]\big),\\
&\langle\Delta_2\Delta_2\rangle_f=O(a^{-6})+O(a^{-9}/\sigma).
\end{aligned}\eqtag{D4}
\end{equation*}
At fixed $p>0$ averaging preserves the frozen spectrum, including the effect of the feature. Shrinking the window first at $\alpha(T)\ne0$ gives a positive $1/\sigma$ divergence [\Eq{15}].

\emheading{E}{Numerical spectra}
Measure $N=\ln[a/a(0)]$ from entry into ultra-slow roll, with $k_{\rm in}=a(0)H$. Set
\begin{equation*}
\eta\equiv\frac{d\ln\epsilon}{dN}=\frac{\alpha}{H}
 =-\frac{6}{1+e^{-6\beta N}+e^{8\beta(N-2.198)}} ,
\eqtag{E1}
\end{equation*}
where $\epsilon=\Pi^2/(2H^2M_{\rm Pl}^2)$ and $M_{\rm Pl}$ is the reduced Planck mass. The widths are $1/(6\beta)$ and $1/(8\beta)$ for $\beta=1,2,4$. Initially $\epsilon=10^{-4}$ and $H^4/(4\pi^2\Pi^2)=2.1\times10^{-9}$.

By \Eq{1}, $V_R^{\prime\prime}/H^2=-\partial_N\eta/2-3\eta/2-\eta^2/4$ and $V_R^{\prime\prime\prime}=(H/\Pi)\partial_N V_R^{\prime\prime}$. Larger $\beta$ narrows both mass features and strengthens the cubic vertices for shorter intervals. We recompute modes and time integrals for each $\beta$.

We use the early Bunch--Davies vacuum, $Z=1$ and $\langle\delta\phi\rangle=0$. Independently we set the renormalized momentum boundary source and initial homogeneous response to zero (\SM{H.1}). At $N_f=12$ linear conversion gives
\begin{equation*}
\begin{pmatrix}\mathcal P_0\\\Delta\mathcal P\end{pmatrix}
=\frac{p^3H^2}{2\pi^2\Pi(N_f)^2}
\begin{pmatrix}P_{\delta\phi}^{(0)}(p,N_f)\\P_{\delta\phi,R}^{(1)}(p,N_f)\end{pmatrix}.
\eqtag{E2}
\end{equation*}
Figure~\ref{fig:scan} shows their sum. The prefactor cancels in the ratio in Fig.~\ref{fig:sharp}. We omit nonlinear slicing effects. For integration and sampling see \SMs{\slink{H.2} and \slink{H.3}}.
  \clearpage
  \onecolumngrid
  \begin{center}\large\bfseries Supplemental Material for\\ \papertitle\end{center}
  \twocolumngrid
\newcounter{smsection}
\newcounter{smss}[smsection]
\renewcommand{\thesmsection}{\Alph{smsection}}
\renewcommand{\thesmss}{\thesmsection.\arabic{smss}}
\newcommand{\smsection}[1]{%
  \par\refstepcounter{smsection}\setcounter{equation}{0}%
  \hypertarget{sec-\thesmsection}{}%
  \pdfbookmark[2]{\thesmsection. #1}{S-\thesmsection}%
  \par\nobreak\addvspace{1.2\baselineskip}\noindent{\bfseries\thesmsection.\enspace #1\par}\nobreak\smallskip\noindent\ignorespaces}
\newcommand{\smsubsection}[1]{%
  \par\refstepcounter{smss}\hypertarget{sec-\thesmss}{}%
  \pdfbookmark[3]{\thesmss. #1}{S-\thesmss}%
  \par\nobreak\addvspace{.8\baselineskip}\noindent{\itshape\thesmss.\enspace #1\par}\nobreak\smallskip\noindent\ignorespaces}
\renewcommand{\theequation}{S\thesmsection.\arabic{equation}}
\renewcommand{\theHequation}{sup.\arabic{smsection}.\arabic{equation}}
\setcounter{figure}{0}
\setcounter{table}{0}
\renewcommand{\thefigure}{S\arabic{figure}}
\renewcommand{\thetable}{S\arabic{table}}
\renewcommand{\theHfigure}{sup.\arabic{figure}}
\renewcommand{\theHtable}{sup.\arabic{table}}
\allowdisplaybreaks[2]
\newcommand{\sect}[1]{\hyperlink{sec-#1}{#1}}
\newcommand{\paper}[1]{\eqref{m:#1}}
\newcommand{\pfig}[2]{\ref{fig:#1}}
\newcommand{\pend}[1]{\EM{#1}}
\pdfbookmark[1]{Supplemental Material}{supp}
\noindent\textit{Guide to the calculations.---}%
Section~\sect{A} derives the diagrams in Fig.~\pfig{loops}{1}. Sections~\sect{B} and \sect{C} sum them at finite momentum, distinguishing the time endpoints from the momentum boundary in Eq.~\paper{6}. Section~\sect{D} matches the two background prescriptions and fixes the kinetic counterterm [Eqs.~\paper{7}--\paper{8b}]. Sections~\sect{E} and \sect{F} compare the soft limit and two approximations for features.

The contact divergence in Eq.~\paper{9} follows independently from the diagrams in Sec.~\sect{B.6} and the field redefinition in Sec.~\sect{G.1}. Section~\sect{G.2} derives the order of limits in Eq.~\paper{15}. Sections~\sect{G.3} and \sect{G.4} recover the spectrum at finite time. Section~\sect{H} gives the numerical calculation for Figs.~\pfig{scan}{2} and \pfig{sharp}{3}.

Equations prefixed by S belong to this supplement. Other equation numbers and all references follow the Letter and its End Matter.

\smsection{Clock action, diagrams, and tadpole condition}\label{sec:model}
Starting from the canonical action, we derive every diagram in Fig.~\pfig{loops}{1}. Imposing zero mean determines both potential insertions. We keep external derivatives to test whether this subtraction suffices for a mode that evolves during the feature.
\smsubsection{From the canonical field to the clock}

On a spatially flat inflationary background let $t$ be cosmic time and $a$ the scale factor. Choose the field orientation so that $\Pi=\dot{\bar\phi}>0$, and define
\begin{equation}\label{eq:A}
 A=-M_{\rm Pl}^2\dot H=\frac{\Pi^2}{2},\qquad C=a^3 A,\qquad
 \alpha=\frac{\dot A}{A}=2\frac{\dot\Pi}{\Pi}.
\end{equation}
At leading order in the decoupling limit, $\epsilon=-\dot H/H^2\ll1$, we retain the full time dependence of $A$ and otherwise neglect the slow variation of $H$. Equivalently, take $M_{\rm Pl}\to\infty$ and $\dot H\to0$ keeping $H$ and $-M_{\rm Pl}^2\dot H$ finite. Over a finite interval, $\alpha/H$ and its dimensionless time derivatives may depart substantially from slow roll. We assume sufficient smoothness for the derivatives and adiabatic expansions below. Even a gradual change in the slow-roll parameters can conceal spikes in higher potential derivatives that affect short modes~\cite{r2}.

Write $\vph=V_R$ for the renormalized potential. Before adding counterterms the flat-slice action and background equation in this approximation are
\begin{equation}\label{eq:phi-action}
 \begin{gathered}
S_\phi=\int dt\,d^3x\,a^3\left[
 \frac12\dot\phi^2-\frac{(\partial_i\phi)^2}{2a^2}-\vph(\phi)\right],\\
 \phi=\bar\phi+\delta\phi,\qquad \dot\Pi+3H\Pi+\vph'(\bar\phi)=0 .
\end{gathered}
\end{equation}
Monotonicity lets us define the clock by $\phi(t,\mathbf x)=\bar\phi(t+\pi(t,\mathbf x))$. Expanding at fixed $t$ using Eq.~\eqref{eq:A} gives
\begin{equation}\label{eq:clock}
 \begin{aligned}
\delta\phi(t,\pi)&=\bar\phi(t+\pi)-\bar\phi(t)\\
 &=\Pi\pi+\frac{\Pi\alpha}{4}\pi^2\\
 &\quad+\frac{\Pi}{12}\left(\dot\alpha+\frac{\alpha^2}{2}\right)\pi^3+O(\pi^4).
\end{aligned}
\end{equation}
Both the field redefinition and the inflaton interactions can generate non-Gaussianity~\cite{jgA}. We retain the cubic term because its contraction with the linear term contributes to the one-loop two-point function.

Insert $\dot\phi=\Pi(t+\pi)(1+\dot\pi)$ and $\partial_i\phi=\Pi(t+\pi)\partial_i\pi$ in Eq.~\eqref{eq:phi-action}. With $G'(y)=2A(y)$,
\begin{equation}\label{eq:drop}
 \begin{aligned}
2a^3 A(t+\pi)\dot\pi
 &=\partial_t\big[a^3G(t+\pi)\big]\\
 &\quad-a^3\big[3HG(t+\pi)+2A(t+\pi)\big].
\end{aligned}
\end{equation}
At the order retained, the background equation implies $\partial_y[A(y)+\vph(\bar\phi(y))+3HG(y)]=0$ along the trajectory. Adding $a^3[A(t+\pi)-\vph(\bar\phi(t+\pi))]$ to the last term of Eq.~\eqref{eq:drop} therefore leaves only a background contribution. We pair the time boundaries on the two branches of the closed time path and transform the initial state accordingly~\cite{r41,b12}. The decoupled canonical clock action is~\cite{r31,r32,r11,r12}
\begin{equation}\label{eq:dec}
 S_{\rm dec}=\int dt\,d^3x\,a^3 A(t+\pi)
 \left[\dot\pi^2-\frac{(\partial_i\pi)^2}{a^2}\right].
\end{equation}
We expand the full $A(t+\pi)$ in $\pi$ through the order needed for the one-loop spectrum.

\smsubsection{Free modes, external response, and local contractions}

With the regulator in place define the dimensionful connected spectrum by
\begin{equation}\label{eq:power}
 \begin{gathered}
\langle\pi_{\mathbf p}(t)\pi_{\mathbf p'}(t)\rangle_c
 =(2\pi)^3\delta^{(3)}(\mathbf p+\mathbf p')P_\pi(p,t),\\
 P_\pi(p,t)=P+\delta P+\cdots,\quad P=|u_p(t)|^2 .
\end{gathered}
\end{equation}
Here $P$ is the tree spectrum and $\delta P$ its one-loop correction, at fixed comoving momentum $p=|\mathbf p|$. The quadratic part of Eq.~\eqref{eq:dec} gives
\begin{equation}\label{eq:mode}
\partial_t(C\dot u_k)+C\frac{k^2}{a^2}u_k=0,\qquad
2C(u_k\dot u_k^*-u_k^*\dot u_k)=i.
\end{equation}
We use positive-frequency Bunch--Davies modes in the smooth constant-$A$ era before the feature. Initial terms at $t_i$ vanish either because background derivatives vanish or by adiabatic switching. We keep a common infrared prescription and use large-momentum expansions only at the ultraviolet end of each integral.

At vertex time $s$, introduce the free Wightman functions and their equal-time bilinears,
\begin{equation}\label{eq:bilinear}
 \begin{gathered}
W_k(t_1,t_2)=u_k(t_1)u_k^*(t_2),\qquad W=W_p(t,s),\\
L_{00}(k,s)=|u_k|^2,\quad L_{01}(k,s)=\Rea(u_k\dot u_k^*),\\
L_{11}(k,s)=|\dot u_k|^2 .
\end{gathered}
\end{equation}
Two external lines at a local insertion give the combinations
\begin{equation}\label{eq:FKN}
 F=\Ima(W^2),\qquad K=\Ima(W\partial_s W),\qquad N=\Ima[(\partial_s W)^2].
\end{equation}
Each depends on $(p;t,s)$. The coincident contractions inside the loop are
\begin{equation}\label{eq:TJ}
 \begin{gathered}
\mathcal T=\int_{\mathbf k}L_{00},\quad J=\int_{\mathbf k}L_{01},\quad
 V=\int_{\mathbf k}L_{11},\\
 U=\int_{\mathbf k}\frac{k^2}{a^2}L_{00},\quad D=V-U,\quad
 \int_{\mathbf k}=\int\frac{d^3 k}{(2\pi)^3}.
\end{gathered}
\end{equation}
The variance $\mathcal T$ is the one in Eq.~\paper{8}. We take time derivatives of the integrand at fixed $\mathbf k$ and track any regulator-dependent integration boundaries separately.

\smsubsection{Interaction Hamiltonian and potential counterterms}

The Legendre transform of Eq.~\eqref{eq:dec} yields the momentum $\mathfrak p_\pi=2a^3 A(t+\pi)\dot\pi$ and Hamiltonian density
\begin{equation}\label{eq:ham}
 \mathcal H=\frac{\mathfrak p_\pi^2}{4a^3A(t+\pi)}
             +aA(t+\pi)(\partial_i\pi)^2 .
\end{equation}
In the interaction picture $\mathfrak p_{\pi,I}=2C\dot\pi_I$. We suppress $I$ and use $T$ and $S$ for time and spatial derivatives at cubic vertices. Expanding $A(t+\pi)$ and its reciprocal gives
\begin{equation}\label{eq:H34}
\begin{aligned}
H_{3,T}&=-C\alpha\int d^3x\,\pi\dot\pi^2,\\
H_{3,S}&=\frac{C\alpha}{a^2}\int d^3x\,\pi(\partial_i\pi)^2,\\
H_{4,K}&=\frac C2(\alpha^2-\dot\alpha)
\int d^3x\,\pi^2\dot\pi^2,\\
H_{4,S}&=\frac{C}{2a^2}(\alpha^2+\dot\alpha)
\int d^3x\,\pi^2(\partial_i\pi)^2.
\end{aligned}
\end{equation}
The Legendre transform contributes a contact term to $H_{4,K}$. Simply negating the interaction Lagrangian misses $C\alpha^2\pi^2\dot\pi^2$ and changes the cancellation between quartic and paired cubic diagrams~\cite{r32,r42}. The role of time boundaries in defining canonical momenta also arises in decoherence of curvature perturbations~\cite{n1}.

First follow Ref.~\cite{r32}. Keep $A(t)$ and the original definition of $\pi$ fixed and impose $\langle\pi\rangle=0$. Introduce only a local potential counterterm with Lagrangian density $a^3 b(t+\pi)$. Removing the background term leaves
\begin{equation}\label{eq:potct}
 \begin{gathered}
S_b=\int dt\,d^3x\,a^3(b_1\pi+b_2\pi^2)+\cdots,\\
 b_1=\dot b,\qquad b_2=\frac12\dot b_1 .
\end{gathered}
\end{equation}
Fixing $b_1$ along the entire trajectory fixes $b_2$. We will identify the remaining counterterms from the two-point function after this subtraction.

\smsubsection{Quartic diagrams and the four ordered cubic pairs}

\begin{figure}[htbp]
 \centering
 \includegraphics[width=.97\linewidth]{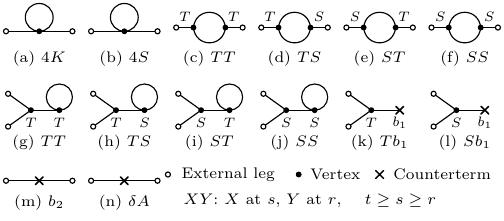}
 \caption{One-loop contractions of the clock. Open circles mark external insertions, filled vertices interactions, and crosses counterterms. Diagrams (a)--(f) contain a quartic vertex or an ordered cubic pair. Diagrams (g)--(l) are tadpoles and linear counterterm insertions. In $XY$, $X$ is later. The tadpole condition fixes (m). The two-point function fixes (n) in Sec.~\ref{sec:match}.}
 \label{fig:graphs}
\end{figure}

For $\mathcal O(t)=\pi_{\mathbf p}(t)\pi_{-\mathbf p}(t)$ expand on the closed time path~\cite{r42,r45,r51}. Keep connected contractions and strip the momentum delta function. With only the potential counterterm included,
\begin{equation}\label{eq:inin}
 \begin{aligned}
&\delta P=i\int_{t_i}^t ds\,\langle[H_4(s)+H_{b_2}(s),\mathcal O(t)]\rangle\\
&\quad-\int_{t_i}^t dt_1\int_{t_i}^{t_1}dt_2\,
 \big\langle[H_3(t_2)+H_{b_1}(t_2),\\
&\hspace{123pt}[H_3(t_1),\mathcal O(t)]]\big\rangle .
\end{aligned}
\end{equation}
Here $H_{b_j}=-\int d^3x\,a^3b_j\pi^j$. At $p>0$ the linear counterterm attaches only to the zero-momentum leg of a cubic vertex. It must therefore occur at the earlier time. Figure~\ref{fig:graphs} identifies all contractions and counterterm insertions.

At the quartic kinetic vertex the external lines can attach to both differentiated fields, both undifferentiated fields, or one of each. The multiplicities are $2,2,8$, respectively. The mixed spatial contraction is odd in $\mathbf p\cdot\mathbf k$ and integrates to zero. Thus
\begin{equation}\label{eq:4raw}
 \begin{aligned}
\delta P_{4K}
 &=2\Ima\int_{t_i}^{t}ds\int_{\mathbf k}
 \frac C2(\alpha^2-\dot\alpha)\\
 &\quad\times\big[2(\partial_s W)^2L_{00}+2W^2L_{11}
 +8W\partial_s W L_{01}\big],\\
 \delta P_{4S}
 &=2\Ima\int_{t_i}^{t}ds\int_{\mathbf k}
 \frac C{a^2}(\alpha^2+\dot\alpha)\\
 &\quad\times(p^2+k^2)W^2L_{00}.
\end{aligned}
\end{equation}

For an ordered pair put $\mathbf q=\mathbf p-\mathbf k$ and $\mathcal K=p^2+k^2+q^2$, and use a subscript $j$ for evaluation at $t_j$. The two contractions in Eq.~\eqref{eq:inin} independent up to complex conjugation share a kernel,
\begin{equation}\label{eq:B}
\begin{aligned}
\mathscr B=W_p(t,t_1)\big[&W_p^*(t,t_2)
W_k^*(t_1,t_2)W_q^*(t_1,t_2)\\
&-W_p(t,t_2)W_k(t_1,t_2)W_q(t_1,t_2)\big].
\end{aligned}
\end{equation}
To specify which lines carry derivatives at vertex $j$, define
\begin{equation}\label{eq:Dop}
\mathbb D_j=\partial_{j,e}\partial_{j,k}
+\partial_{j,e}\partial_{j,q}+\partial_{j,k}\partial_{j,q}.
\end{equation}
Here $\partial_{j,e}$, $\partial_{j,k}$, and $\partial_{j,q}$ act only on the external, $k$, and $q$ lines, respectively. The pairwise dot products of the three incoming momenta sum to $-\mathcal K/2$. Summing both assignments of the differentiated legs for each undifferentiated leg gives $-2 C_j\alpha_j\mathbb D_j$ and $C_j\alpha_j\mathcal K/a_j^2$. Including external exchange and the symmetry factor for the internal pair gives
\begin{equation}\label{eq:Ixy}
\begin{aligned}
\mathcal I_{TT}&=8C_1C_2\alpha_1\alpha_2
\operatorname{Re}[\mathbb D_1\mathbb D_2\mathscr B],\\
\mathcal I_{TS}&=-\frac{4C_1C_2\alpha_1\alpha_2\mathcal K}{a_2^2}
\operatorname{Re}[\mathbb D_1\mathscr B],\\
\mathcal I_{ST}&=-\frac{4C_1C_2\alpha_1\alpha_2\mathcal K}{a_1^2}
\operatorname{Re}[\mathbb D_2\mathscr B],\\
\mathcal I_{SS}&=\frac{2C_1C_2\alpha_1\alpha_2\mathcal K^2}{a_1^2a_2^2}
\operatorname{Re}\mathscr B.
\end{aligned}
\end{equation}
All four kernels are integrated over the same triangular domain,
\begin{equation}\label{eq:Pfish}
\delta P_{\rm fish}=
\int_{t_i}^{t}dt_1\int_{t_i}^{t_1}dt_2
\int_{\mathbf k}\sum_{X,Y=T,S}\mathcal I_{XY}.
\end{equation}
We keep $TS$ and $ST$ separate because the two derivative assignments occur in opposite time order. The letters $T,S$ label derivative types on either branch of the contour.

\smsubsection{Tadpoles and the one-point subtraction}

The one-point insertion carries zero momentum while the external momentum remains $p$. Contract the earlier vertex in Fig.~\ref{fig:graphs}(g)--(j) to a zero-momentum line. Summing the derivative assignments at the later vertex gives
\begin{equation}\label{eq:tadraw}
 \begin{aligned}
\delta P_{\rm tad}&=2\int_{t_i}^t ds\,C\alpha \bigg[
 \left(-2N+\frac{2p^2}{a^2}F\right)\pi_{\rm tad}\\
 &\hspace{89pt}-4K(\dot\pi)_{\rm tad}\bigg].
\end{aligned}
\end{equation}
Equation~\eqref{eq:mode} fixes the zero-momentum response,
\begin{equation}\label{eq:R0}
R_0(s,r)=-\frac12\int_r^s\frac{d\tau}{C(\tau)},\qquad
C(r)\partial_rR_0(s,r)=\frac12.
\end{equation}
This is the $p\to0$ limit of $2\Ima W_p(s,r)$. Separating the terms according to whether a derivative acts on the zero-momentum line gives~\cite{r32}
\begin{equation}\label{eq:tadbridge}
 \begin{aligned}
\pi_{\rm tad}(s)&=\int_{t_i}^{s}dr\,
 \big[-C\alpha D R_0(s,r)\\
 &\hspace{46pt}-2C\alpha J\partial_rR_0(s,r)\big],
\end{aligned}
\end{equation}
with $C,\alpha,D,J$ evaluated at $r$. The mode equation gives $\partial_r(CJ)=CD$. Integrate the second term by parts using $R_0(s,s)=0$ to obtain
\begin{equation}\label{eq:Sigma}
\pi_{\rm tad}(s)
=\int_{t_i}^{s}dr\,C(r)R_0(s,r)\Sigma(r),
\qquad
\Sigma=\alpha D+2\dot\alpha J.
\end{equation}
The last step in the tadpole cancellation involves $(\dot\pi)_{\rm tad}$ in Eq.~\eqref{eq:tadraw}. A Wick contraction differentiates the late end of the zero-momentum line. Differentiating Eq.~\eqref{eq:tadbridge} also acts on the upper limit, giving
\begin{equation}\label{eq:tadlim}
\left[-2C(r)\alpha(r)J(r)\partial_rR_0(s,r)\right]_{r=s^-}
=-\alpha(s)J(s).
\end{equation}
The difference is a contact term fixed by the equal-time commutator,
\begin{equation}\label{eq:tadcontact}
(\dot\pi)_{\rm tad}=\partial_s\pi_{\rm tad}+\alpha J.
\end{equation}

For the same zero-momentum line the linear counterterm contributes $-\int_{t_i}^s dr\,a^3(r)b_1(r)R_0(s,r)$. Requiring it to cancel Eq.~\eqref{eq:Sigma} at every time fixes
\begin{equation}\label{eq:bcoeff}
a^3b_1=C\Sigma,\qquad b_1=A\Sigma,\qquad
b_2=\frac12\partial_s(A\Sigma).
\end{equation}
This derivative-free counterterm has no endpoint of the form \eqref{eq:tadlim}. In Eq.~\eqref{eq:tadraw} it cancels all terms involving $N$ and $p^2F/a^2$, leaving only the $\alpha J$ contribution to the $K$ term. Including the quadratic potential insertion we obtain
\begin{equation}\label{eq:tadb}
 \begin{aligned}
\delta P_{\rm tad+b_1}&=-8\int_{t_i}^t ds\,C\alpha^2KJ,\\
 \delta P_{b_2}&=-4\int_{t_i}^t ds\,a^3 b_2 F .
\end{aligned}
\end{equation}
The cancellation holds at finite $p$ because we retained the derivatives on the external lines. The contact term in Eq.~\eqref{eq:tadcontact} comes from a time endpoint. The divergence in Eq.~\paper{9} comes from two lines connecting the observation points.
\smsection{Combining vertices before the ultraviolet expansion}\label{sec:vertex}

The terms $L_{11}$ and $k^2L_{00}/a^2$ in Eq.~\eqref{eq:4raw} separately produce quartic divergences. Derivatives at either cubic vertex in Eq.~\eqref{eq:Ixy} also introduce positive powers of $k$. To compare them at fixed $p$, we combine the interactions at each vertex using the free equations before expanding the loop lines. Integration by parts then separates coincident vertices, the observation endpoint, and the history~\cite{r32,r42,r44,b9}. This separation yields the linear contact divergence in Sec.~\sect{B.6} independently of the background subtraction.

\smsubsection{A free-mode identity at each vertex}

Let $f_e,f_k,f_q$ meet at one vertex. Each may be a free mode or its complex conjugate. The product rule for $\mathcal L=\partial_s(C\partial_s)$ gives
\begin{equation}\label{eq:prod}
 \begin{aligned}
 \mathcal L(f_ef_kf_q)
 &=(\mathcal L f_e)f_kf_q+f_e(\mathcal L f_k)f_q+f_ef_k(\mathcal L f_q)
\\ &\quad +2C\mathbb D(f_ef_kf_q)\\
 &=C\left(2\mathbb D-\frac{\mathcal K}{a^2}\right)(f_ef_kf_q).
 \end{aligned}
\end{equation}
The mixed derivatives reproduce the time vertex. By Eq.~\eqref{eq:mode} the second derivatives on individual lines reproduce the spatial vertex. Hence
\begin{equation}\label{eq:Tid}
-C\alpha\left(2\mathbb D-\frac{\mathcal K}{a^2}\right)(f_ef_kf_q)
=-\alpha\,\partial_s\left[C\partial_s(f_ef_kf_q)\right].
\end{equation}
Equation~\eqref{eq:Tid} retains $\dot u_p$ through the full external mode equation. Applying it twice combines the four terms in Eq.~\eqref{eq:Ixy} into
\begin{equation}\label{eq:fishL}
\delta P_{\rm fish}
=2\operatorname{Re}\int_{t_i}^{t}dt_1
\int_{t_i}^{t_1}dt_2\int_{\mathbf k}
\alpha_1\alpha_2\,\mathcal L_1\mathcal L_2\mathscr B .
\end{equation}
Here $\mathcal L_j=\partial_{t_j}(C_j\partial_{t_j})$ acts only on the propagator product. Both $\alpha_j$ are outside the derivatives, which we can transfer to them by parts.

\smsubsection{Coincident vertices, observation, and history}

Integrate over the earlier time $t_2$ first. Define
\begin{equation}\label{eq:c3}
 c_3=\partial_s(C\dot\alpha)=C[\ddot\alpha+(3H+\alpha)\dot\alpha] .
\end{equation}
For $X=\mathcal L_1\Bker$, two integrations by parts give
\begin{equation}\label{eq:ibp2}
\int_{t_i}^{t_1}dt_2\,\alpha_2\mathcal L_2X
=\left[C_2(\alpha_2\partial_2X-\dot\alpha_2X)\right]_{t_i}^{t_1^-}
+\int_{t_i}^{t_1}dt_2\,c_{3,2}X.
\end{equation}
The initial term vanishes. The upper limit brings the vertices together. Evaluate $\partial_2 X$ at $t_1>t_2$ before taking $t_2\to t_1^-$ to retain the equal-time term fixed by the Wronskian.

Reverse the order of integration in the remaining triangle and integrate twice by parts in $t_1$,
\begin{equation}\label{eq:ibp1}
\int_{t_2}^{t}dt_1\,\alpha_1\mathcal L_1\mathscr B
=\left[C_1(\alpha_1\partial_1\mathscr B-\dot\alpha_1\mathscr B)
\right]_{t_2^+}^{t}
+\int_{t_2}^{t}dt_1\,c_{3,1}\mathscr B.
\end{equation}
The lower limit $t_1=t_2^+$ again brings the vertices together. The upper limit $t_1=t$ fixes the later vertex at observation. Combining the two steps gives
\begin{equation}\label{eq:three}
\delta P_{\rm fish}
=\delta P_{\rm diag}+\delta P_{\rm obs}+\delta P_{\rm pot}.
\end{equation}
where
\begin{equation}\label{eq:diagfull}
\begin{aligned}
\delta P_{\rm diag}
=2\operatorname{Re}\int_{t_i}^{t}ds\int_{\mathbf k}
\big\{&
\alpha C[\alpha\,\mathcal L_1\partial_2\mathscr B
-\dot\alpha\,\mathcal L_1\mathscr B]\\
&-c_3C[\alpha\partial_1\mathscr B-\dot\alpha\mathscr B]
\big\}_{t_1=t_2=s},
\end{aligned}
\end{equation}
\begin{equation}\label{eq:obsfull}
\delta P_{\rm obs}
=2\operatorname{Re}\int_{t_i}^{t}dt_2\int_{\mathbf k}
c_{3,2}C(t)[\alpha(t)\partial_1\mathscr B-\dot\alpha(t)\mathscr B]_{t_1=t},
\end{equation}
\begin{equation}\label{eq:potfull}
\delta P_{\rm pot}
=2\operatorname{Re}\int_{t_i}^{t}dt_1
\int_{t_i}^{t_1}dt_2\int_{\mathbf k}c_{3,1}c_{3,2}\mathscr B.
\end{equation}
The single time integral in Eq.~\eqref{eq:diagfull} combines with the quartic and residual tadpole terms. Equation~\eqref{eq:obsfull} retains one earlier vertex when observation takes place during the feature. In Eq.~\eqref{eq:potfull} the derivatives have moved from the propagators to the couplings. This term has the form of a pair of cubic vertices with Hamiltonian density $-c_3\pi^3/6$. The decomposition in Eq.~\eqref{eq:three} is exact.

\smsubsection{Adiabatic expansion of local contractions}\label{sec:uv}
We extract local divergences by comparing radial integrands. We leave the finite normalization and choice of subtraction to Sec.~\sect{D}~\cite{r33,r53,r54,r55,n5}.

Route the loop momenta as $\mathbf k$ and $\mathbf q=\mathbf p-\mathbf k$. Differentiate at fixed $\mathbf k$, retain all time endpoints, and then average over the direction of $\mathbf k$. With the radial measure $k^2dk/(2\pi^2)$ the powers $k^3,k^2,k,1,k^{-1}$ correspond to quartic, cubic, quadratic, linear, and logarithmic divergences. We write
\begin{equation}\label{eq:I}
 I_n=\int^\infty dk\,k^{n-1}\quad(n=1,2,3,4),\qquad
 I_{\log}=\int^\infty\frac{dk}{k}
\end{equation}
with the lower limit in the adiabatic regime. Shifting it changes finite terms. We write $[X]_n$ or $[X]_{\log}$ for a divergent coefficient times its formal integral and $[X]_{\rm UV}$ for their sum. The symbol $\eqUV$ denotes equality up to a UV-integrable radial remainder after angular averaging. This comparison retains power divergences even in schemes in which they produce no pole.

Set $d\tau=ds/a$ and $v_k=a\sqrt{2A}\,u_k$. In this subsection primes denote conformal time derivatives. Equation~\eqref{eq:mode} implies
\begin{equation}\label{eq:Q}
v_k''+(k^2-a^2Q)v_k=0,\qquad
Q=2H^2+\frac32H\alpha+\frac12\dot\alpha+\frac14\alpha^2.
\end{equation}
The coefficient generated by integration by parts in Eq.~\eqref{eq:c3} therefore satisfies
\begin{equation}\label{eq:Qdot}
2\dot Q=\ddot\alpha+(3H+\alpha)\dot\alpha=\frac{c_3}{C}.
\end{equation}
When $k/a$ far exceeds the background frequencies, use a local adiabatic expansion~\cite{r28,r55} of the positive-frequency mode,
\[
 v_k=\frac{1}{\sqrt{2\Omega_k}}\exp\left(-i\int^\tau\Omega_k\,d\tau'\right).
\]
Substitution in the mode equation gives
\begin{equation}\label{eq:WKB}
\Omega_k^2=k^2-a^2Q-\frac{\Omega_k''}{2\Omega_k}
+\frac{3(\Omega_k')^2}{4\Omega_k^2}.
\end{equation}
Beginning with $\Omega_k=k+O(k^{-1})$ gives the first correction $-a^2Q/(2k)$. A second iteration yields
\begin{equation}\label{eq:Omega}
 \Omega_k=k-\frac{a^2Q}{2k}+\frac{(a^2Q)''-a^4Q^2}{8k^3}+O(k^{-5}).
\end{equation}
Using $(a^2Q)''=a^4(\ddot Q+5H\dot Q+6H^2Q)$ to expand $|u_k|^2=(4a^2A\Omega_k)^{-1}$ gives
\begin{equation}\label{eq:L00}
\begin{aligned}
|u_k|^2
&=\frac{1}{4a^2Ak}+\frac{Q}{8Ak^3}
+\frac{a^2\mathcal S_4}{32Ak^5}+O(k^{-7}),\\
\mathcal S_4
&=3Q^2-\ddot Q-5H\dot Q-6H^2Q.
\end{aligned}
\end{equation}
The two spatial derivatives in $U$ supply $k^2/a^2$. With the radial measure the $k^{-5}$ term therefore contributes a logarithm. We use the exact external modes throughout the feature.

At each momentum the free equation implies
\begin{equation}\label{eq:Ldiff}
\partial_sL_{00}=2L_{01},\qquad
\partial_s(CL_{01})
=C\left(L_{11}-\frac{k^2}{a^2}L_{00}\right).
\end{equation}
Thus $\dot{\mathcal T}=2J$ and $\partial_s(CJ)=CD$ at the integrand level. Differentiating Eq.~\eqref{eq:L00} gives
\begin{equation}\label{eq:L01}
\begin{aligned}
L_{01}&=-\frac{2H+\alpha}{8a^2Ak}
+\frac{\dot Q-\alpha Q}{16Ak^3}+O(k^{-5}),\\
L_{11}-\frac{k^2}{a^2}L_{00}
&=-\frac{\dot\alpha+H(2H+\alpha)}{8a^2Ak}\\
&\quad+\frac{\ddot Q+(3H-\alpha)\dot Q-(\dot\alpha+3H\alpha)Q}{16Ak^3}
+O(k^{-5}).
\end{aligned}
\end{equation}
Including $k^2dk/(2\pi^2)$, the UV parts of the coincident integrals are
\begin{equation}\label{eq:tails}
 \begin{aligned}
 {}[\mathcal{T}]_{\rm UV}&=\frac{I_2}{8\pi^2a^2 A}+\frac{Q}{16\pi^2 A}\Ilog,\\
 {}[J]_{\rm UV}&=-\frac{2H+\alpha}{16\pi^2a^2 A}I_2+\frac{\dot Q-\alpha Q}{32\pi^2 A}\Ilog,\\
 {}[D]_{\rm UV}&=-\frac{\dot\alpha+H(2H+\alpha)}{16\pi^2a^2 A}I_2
 \\ &\quad+\frac{\ddot Q+(3H-\alpha)\dot Q-(\dot\alpha+3H\alpha)Q}{32\pi^2 A}\Ilog,\\
 {}[U]_{\rm UV}&=\frac{I_4}{8\pi^2a^4 A}+\frac{Q}{16\pi^2a^2 A}I_2+\frac{\mathcal S_4}{64\pi^2 A}\Ilog,\\
 {}[V]_{\rm UV}&=[U]_{\rm UV}+[D]_{\rm UV}.
 \end{aligned}
\end{equation}
The factors $-2H$ and $-4H$ arise from differentiation at fixed $k$,
\begin{equation}\label{eq:fixedk}
\left.\partial_t\frac{k}{a^2}\right|_k=-2H\frac{k}{a^2},\qquad
\left.\partial_t\frac{k^3}{a^4}\right|_k=-4H\frac{k^3}{a^4}.
\end{equation}
A time-dependent integration domain also contributes through its boundary (Sec.~\sect{D.1}).

\smsubsection{Derivatives at coincident vertices}

To avoid counting any contribution twice, separate the two time structures before taking coincidence. Let $W_j=W_p(t,t_j)$ and use $(t_1,t_2)$ as the time arguments of $W_k,W_q$. All background coefficients are real, so we can first take the real part of Eq.~\eqref{eq:B},
\begin{equation}\label{eq:split}
 \begin{aligned}
 \Rea\Bker&=\Bker_{\rm a}+\Bker_{\rm s},\\
 \Bker_{\rm a}&=2\Ima W_1\,\Rea W_2\,\Ima(W_k W_q),\\
 \Bker_{\rm s}&=2\Ima W_1\,\Ima W_2\,\Rea(W_k W_q).
 \end{aligned}
\end{equation}
The labels $\mathrm a$ and $\mathrm s$ describe the parts of the internal product antisymmetric and symmetric under exchange of the vertex times. In particular, $\Rea(W_kW_q)$ contains $-\Ima W_k\,\Ima W_q$, a product of commutators lost in a classical statistical average~\cite{b97}. We use Eq.~\eqref{eq:three} on $\Bker_{\rm a}$ only. We evaluate $\Bker_{\rm s}$ directly from Eq.~\eqref{eq:fishL} in Sec.~\sect{B.6}.

In the one-sided limit $t_1\to s^+$, $t_2\to s^-$, the Wronskian gives
\begin{equation}\label{eq:Wdiag}
\begin{aligned}
\left.\partial_1W_k\right|_{t_1=t_2=s}&=L_{01}(k,s)-\frac i{4C},\\
\left.\partial_2W_k\right|_{t_1=t_2=s}&=L_{01}(k,s)+\frac i{4C},\\
\left.\partial_1\partial_2W_k\right|_{t_1=t_2=s}&=L_{11}(k,s).
\end{aligned}
\end{equation}
The same relations hold for the $q$ line. With $M_{ab}=L_{ab}(k,s)+L_{ab}(q,s)$ and $Y=\Ima(W_kW_q)$, at coincidence
\begin{equation}\label{eq:Y1}
 Y=0,\qquad \partial_1Y=-\frac{M_{00}}{4C},\qquad
 \partial_2Y=\frac{M_{00}}{4C},\qquad \partial_1\partial_2Y=0 .
\end{equation}
We also need
\[
 \mathcal L_1(W_kW_q)=-\frac{C_1(k^2+q^2)}{a_1^2}W_kW_q
       +2C_1(\partial_1W_k)(\partial_1 W_q)
\]
Differentiate first and then take coincidence to obtain
\begin{equation}\label{eq:Y2}
 \mathcal L_1 Y=-\frac{M_{01}}{2},\qquad
 \mathcal L_1\partial_2Y=-\frac{k^2+q^2}{4a^2}M_{00}-\frac{M_{11}}{2}.
\end{equation}
The external Wronskian gives $\Ima(W^*\partial_s W)=P/(4C)$, hence
\begin{equation}\label{eq:externalW}
 2\Rea W\,\Ima\partial_s W=K+\frac{P}{4C},\qquad
 2\Ima W\,\Rea\partial_s W=K-\frac{P}{4C}.
\end{equation}
For example, in $\mathcal L_1\Bker_{\rm a}$ the mixed derivative of $\Ima W_1$ and $Y$ gives
$4C\Rea W\,\Ima(\partial_s W)\partial_1Y$. This contains the first combination in Eq.~\eqref{eq:externalW}. Substituting in turn gives
\begin{equation}\label{eq:Baderiv}
 \begin{aligned}
 \Bker_{\rm a}&=0,\qquad \partial_1\Bker_{\rm a}=-\frac{F}{4C}M_{00},\\
 \mathcal L_1\Bker_{\rm a}
 &=-\frac12\left(K+\frac{P}{4C}\right)M_{00}-\frac F2M_{01},\\
 \mathcal L_1\partial_2\Bker_{\rm a}
 &=-\frac N2M_{00}-\frac12\left(K-\frac{P}{4C}\right)M_{01}
\\ &\quad-\frac F2\left(\frac{\mathcal K}{2a^2}M_{00}+M_{11}\right).
 \end{aligned}
\end{equation}
The $p^2$ part of $\mathcal K$ in the last line comes from the external equation. Substituting the four expressions in Eq.~\eqref{eq:diagfull} yields
\begin{equation}\label{eq:diagM}
 \begin{aligned}
\delta P_{{\rm diag},\mathrm a}
 &=\int_{t_i}^t ds\int_{\mathbf k}\bigg\{
 -C\alpha^2\bigg[NM_{00}+\left(K-\frac P{4C}\right)M_{01}\\
 &\qquad +F\left(\frac{\mathcal K}{2a^2}M_{00}+M_{11}\right)\bigg]\\
 &\quad+C\alpha\dot\alpha\left[\left(K+\frac P{4C}\right)M_{00}+FM_{01}\right]\\
 &\quad+\frac{\alpha c_3 F}{2}M_{00}\bigg\}.
\end{aligned}
\end{equation}
To combine this result with Eq.~\eqref{eq:4raw}, we compare the large-momentum behavior of the unequal internal pair with that of a single loop line.

\smsubsection{Angular averages at finite external momentum}

The replacement $q\to k$ in $L_{ab}(q,s)$ needs justification even for the divergent part. Work at $k>p$ and let $x=\hat{\mathbf p}\cdot\hat{\mathbf k}$, so $q^2=k^2+p^2-2kpx$. Changing variables gives
\begin{equation}\label{eq:angular}
 \begin{aligned}
\langle q^\nu\rangle_\Omega
 &=\frac12\int_{-1}^1dx\,q^\nu
\\ &=\frac{(k+p)^{\nu+2}-(k-p)^{\nu+2}}{2kp(\nu+2)}
 ,\quad (\nu\ne-2).
\end{aligned}
\end{equation}
We need four angular averages,
\begin{equation}\label{eq:averages}
 \begin{aligned}
 \langle q\rangle_\Omega&=k+\frac{p^2}{3k},&
 \langle q^{-1}\rangle_\Omega&=\frac1k,\\
 \langle q^{-3}\rangle_\Omega&=\frac{1}{k(k^2-p^2)},&
 \langle q^{-5}\rangle_\Omega&=\frac{3k^2+p^2}{3k(k^2-p^2)^3}.
 \end{aligned}
\end{equation}
In $M_{00}$ and $M_{01}$ without additional momentum factors, $q^{-1}$ averages to $k^{-1}$ exactly. At order $q^{-3}$ the difference is
\begin{equation}\label{eq:difference}
 \langle q^{-3}\rangle_\Omega-k^{-3}=\frac{p^2}{k^3(k^2-p^2)}=O(k^{-5}).
\end{equation}
It is therefore sufficient to use $2L_{00}(k,s)$ and $2L_{01}(k,s)$ for the divergent parts of these two quantities.

The momentum weights in Eq.~\eqref{eq:diagM} require a separate check at each adiabatic order. Define the differences
\begin{equation}\label{eq:Delta}
 \begin{aligned}
 \Delta_{\mathcal KL}&=\langle\mathcal K M_{00}\rangle_\Omega-4(k^2+p^2)L_{00}(k,s),\\
 \Delta_V&=\langle M_{11}\rangle_\Omega-2L_{11}(k,s).
 \end{aligned}
\end{equation}
Only the argument of $L_{ab}$ changes. We keep the explicit $\mathcal K$, whose average is $2(k^2+p^2)$.

At leading adiabatic order $L_{00}=1/(4a^2Ak)$ and $L_{11}=k/(4a^4A)$. Using $\mathcal K=k^2+p^2+q^2$ gives
\begin{equation}\label{eq:angle0}
\begin{aligned}
\left\langle\mathcal K\left(\frac1k+\frac1q\right)\right\rangle_\Omega
&=\frac{2(k^2+p^2)}k
+(k^2+p^2)\left\langle\frac1q\right\rangle_\Omega+\langle q\rangle_\Omega\\
&=4k+\frac{10p^2}{3k},\\
\langle k+q\rangle_\Omega&=2k+\frac{p^2}{3k}.
\end{aligned}
\end{equation}
The differences in Eq.~\eqref{eq:Delta} are therefore
\begin{equation}\label{eq:delta0}
 \begin{aligned}
 \Delta_{\mathcal KL}^{(0)}
 &=\frac1{4a^2A}\left(4k+\frac{10p^2}{3k}-\frac{4(k^2+p^2)}k\right)
 =-\frac{p^2}{6a^2Ak},\\
 \Delta_V^{(0)}
 &=\frac1{4a^4A}\big(\langle q\rangle_\Omega-k\big)=\frac{p^2}{12a^4Ak}.
 \end{aligned}
\end{equation}
Each term by itself produces a quadratic divergence after including the radial measure.

At second adiabatic order the contribution $Q/(8Ak^3)$ to $L_{00}$ is weighted by $\mathcal K$. The relevant difference is
\begin{equation}\label{eq:delta2}
 \begin{aligned}
&\big\langle\mathcal K(q^{-3}-k^{-3})\big\rangle_\Omega\\
&\quad=\frac{k^2+p^2}{k(k^2-p^2)}+\frac1k-\frac{2(k^2+p^2)}{k^3}\\
&\quad=\frac{2p^4}{k^3(k^2-p^2)} .
\end{aligned}
\end{equation}
The corresponding $L_{11}$ coefficient $[Q-\dot\alpha-H(2H+\alpha)]/(8a^2A)$ multiplies $\langle q^{-1}\rangle_\Omega-k^{-1}=0$. Neither difference produces a logarithm.

At fourth order we retain both $k^{-3}$ coefficients in $\mathcal K L_{00}$ and $L_{11}$. Equation~\eqref{eq:averages} gives
\begin{equation}\label{eq:delta4}
 \begin{aligned}
&\big\langle\mathcal K(q^{-5}-k^{-5})\big\rangle_\Omega\\
 &\quad=(k^2+p^2)\langle q^{-5}\rangle_\Omega+\langle q^{-3}\rangle_\Omega
 -\frac{2(k^2+p^2)}{k^5}\\
 &\quad=O(k^{-5}).
\end{aligned}
\end{equation}
Equation~\eqref{eq:difference} controls the $L_{11}$ difference. Higher orders are integrable separately. Combining with the weights in Eq.~\eqref{eq:diagM} now gives
\begin{equation}\label{eq:angularcancel}
\frac{\Delta_{\mathcal KL}}{2a^2}+\Delta_V
 =-\frac{p^2}{12a^4Ak}+\frac{p^2}{12a^4Ak}+O(k^{-5})=O(k^{-5}) .
\end{equation}
Including the radial measure, the difference is $O(k^{-3})$. In this weighted sum, replacing $L_{ab}(q)$ by $L_{ab}(k)$ while retaining $\mathcal K$ preserves the divergent coefficients. The additional $q-k$ terms cancel, leaving the kinetic divergence in Eq.~\paper{6}.

We can now express the coincident endpoint in Eq.~\eqref{eq:diagM} through the same integrals as the quartic vertices,
\begin{equation}\label{eq:diagTJ}
 \begin{aligned}
\delta P_{{\rm diag},\mathrm a}
 &\eqUV\int_{t_i}^{t}ds\,\Big\{
 -2C\alpha^2 N\mathcal T-2C\alpha^2 KJ\\
 &\quad-2C\alpha^2 F(V+U+p^2\mathcal T/a^2)\\
 &\quad+2C\alpha\dot\alpha K\mathcal T+2C\alpha\dot\alpha FJ+\alpha c_3 F\mathcal T\\
 &\quad+\tfrac P2(\alpha^2 J+\alpha\dot\alpha\mathcal T)\Big\}.
\end{aligned}
\end{equation}
The last line is precisely the external Wronskian contribution from Eq.~\eqref{eq:externalW}.

\smsubsection{Time symmetry and the linear contact divergence}\label{subsec:contact}

We now compute the entire contribution from $\Bker_{\rm s}$ in Eq.~\eqref{eq:split}. The product $W_k W_q$ factorizes into $u_k(t_1)u_q(t_1)$ and $u_k^*(t_2)u_q^*(t_2)$. Taking the real part makes the integrand symmetric under $t_1\leftrightarrow t_2$. The ordered integral in Eq.~\eqref{eq:fishL} is half the integral over the square. Thus
\begin{equation}\label{eq:square}
\delta P_{{\rm fish},{\rm sym}}
 =2\int_{\mathbf k}\left|\int_{t_i}^t ds\,\alpha\mathcal L_s
 [(\Ima W)\,u_k(s)u_q(s)]\right|^2 .
\end{equation}
Integrate the amplitude by parts twice. The initial boundary vanishes, and at observation
\begin{equation}\label{eq:ImW}
 \Ima W_p(t,t)=0,\qquad \left.C(s)\partial_s\Ima W_p(t,s)\right|_{s=t}=\frac14 .
\end{equation}
It follows that
\begin{equation}\label{eq:Jamp}
 \begin{aligned}
&\int_{t_i}^t ds\,\alpha\mathcal L_s[(\Ima W_p(t,s))\,u_k(s)u_q(s)]\\
&\qquad=\frac{\alpha(t)}4u_k(t)u_q(t)+\mathcal J_{\mathbf k},\\
&\mathcal J_{\mathbf k}=\int_{t_i}^t ds\,c_3(s)\Ima W_p(t,s)\,u_k(s)u_q(s).
\end{aligned}
\end{equation}
Expanding the squared modulus gives
\begin{equation}\label{eq:square3}
\begin{aligned}
\delta P_{{\rm fish},{\rm sym}}
={}&\frac{\alpha(t)^2}{8}\int_{\mathbf k}L_{00}(k,t)L_{00}(q,t)\\
&+\alpha(t)\operatorname{Re}\int_{\mathbf k}
u_k(t)u_q(t)\mathcal J_{\mathbf k}^*
+2\int_{\mathbf k}|\mathcal J_{\mathbf k}|^2.
\end{aligned}
\end{equation}

This form explains why differentiating the propagators directly can suggest a spurious cubic divergence. At coincidence,
\begin{equation}\label{eq:wrons}
\begin{aligned}
\operatorname{Re}[(\partial_1W_k)(\partial_1W_q)]
&=L_{01}(k,s)L_{01}(q,s)-\frac1{16C^2},\\
\operatorname{Re}[(\partial_1W_k)(\partial_2W_q)]
&=L_{01}(k,s)L_{01}(q,s)+\frac1{16C^2}.
\end{aligned}
\end{equation}
Any $k$-independent constant multiplied by $k^2dk$ would produce $I_3$. The products of two Wronskians in $\mathcal L_1\Bker_{\rm s}$ and $\mathcal L_1\partial_2\Bker_{\rm s}$ are $-(\Ima W)^2/(4C)$ and $\Ima W\,\partial_s\Ima W/(4C)$, respectively. In Eq.~\eqref{eq:diagfull} they combine to give
\begin{equation}\label{eq:cubic}
 \frac{\alpha^2}{2}\Ima W\,\partial_s\Ima W
 +\frac{\alpha\dot\alpha}{2}(\Ima W)^2
 =\partial_s\left[\frac{\alpha^2}{4}(\Ima W)^2\right].
\end{equation}
Since $\alpha(t_i)=0$ and $\Ima W_p(t,t)=0$, the time integral in Eq.~\eqref{eq:cubic} vanishes at each $\mathbf k$.

To test the interference term in Eq.~\eqref{eq:square3}, we need the leading behavior of the history amplitude $\mathcal J_{\mathbf k}$. Choose phases so that
\begin{equation}\label{eq:ukq}
 u_k(s)u_q(s)=\frac{e^{-i(k+q)\tau(s)}}{4a(s)^2 A(s)\sqrt{kq}}\big[1+O(k^{-1})\big].
\end{equation}
On a smooth finite interval the nonoscillatory amplitude and the required derivatives have uniform large-$k$ expansions. Integrating by parts with $\partial_s e^{-i(k+q)\tau}=-i(k+q)e^{-i(k+q)\tau}/a$ gives zero at both endpoints. A second integration yields, for the leading amplitude,
\begin{equation}\label{eq:Jparts}
 \begin{aligned}
 \mathcal J_{\mathbf k}={}&
 \left[\frac{a e^{-i(k+q)\tau}}{4\sqrt{kq}(k+q)^2}
       \partial_s\left(\frac{c_3\Ima W}{aA}\right)\right]_{t_i}^{t}\\
 &-\frac{1}{4\sqrt{kq}(k+q)^2}\int_{t_i}^t ds\, e^{-i(k+q)\tau}
\\ &\quad\times\partial_s\left[a\,\partial_s\left(\frac{c_3\Ima W}{aA}\right)\right]+O(k^{-4}).
 \end{aligned}
\end{equation}
Another integration by parts suppresses the remaining oscillatory integral by one more power of $k$. The subleading amplitude in Eq.~\eqref{eq:ukq} still multiplies $\Ima W$ and likewise has vanishing first endpoints. Equation~\eqref{eq:ImW} gives
\begin{equation}\label{eq:Jlead}
\begin{aligned}
\mathcal J_{\mathbf k}
&=\frac{c_3(t)e^{-i(k+q)\tau(t)}}
{16A(t)C(t)\sqrt{kq}(k+q)^2}+O(k^{-4})\\
&=\frac{a(t)^2c_3(t)}{4C(t)(k+q)^2}
u_k(t)u_q(t)+O(k^{-4}).
\end{aligned}
\end{equation}
Substitute into the last two terms of Eq.~\eqref{eq:square3} and average over angles. Their radial integrands are
\begin{equation}\label{eq:Jtail}
 \begin{aligned}
 \frac{\alpha k^2}{2\pi^2}
  \left\langle\Rea[u_k u_q\mathcal J_{\mathbf k}^*]\right\rangle_\Omega
 &=\frac{\alpha c_3}{512\pi^2 Ca^2A^2}\frac1{k^2}+O(k^{-3}),\\
 \frac{k^2}{\pi^2}\langle|\mathcal J_{\mathbf k}|^2\rangle_\Omega
 &=\frac{c_3^2}{4096\pi^2 C^2 A^2}\frac1{k^4}+O(k^{-5}).
 \end{aligned}
\end{equation}
All background quantities on the right are evaluated at $t$. Both tails are absolutely integrable.

Only the pure endpoint square can diverge. By Eq.~\eqref{eq:averages},
\[
 \langle L_{00}(k,t)L_{00}(q,t)\rangle_\Omega
 =\frac{1}{16a(t)^4 A(t)^2 k^2}+O(k^{-4}).
\]
Including the radial measure and the coefficient in Eq.~\eqref{eq:square3} leaves
\begin{equation}\label{eq:contact}
\mathcal D_1(t)\equiv[\delta P_{{\rm fish},{\rm sym}}]_{\rm UV}
 =\frac{\alpha(t)^2}{256\pi^2a(t)^4 A(t)^2}\,I_1 .
\end{equation}
This is Eq.~\paper{9}. The coefficient is independent of $p$, so its Fourier transform is proportional to $\delta^{(3)}(\mathbf x-\mathbf y)$. It depends on the background at observation and vanishes on a constant-$A$ final interval. During ideal ultra-slow roll, $\alpha=-6H$ and $A\propto a^{-6}$, so the same coefficient grows as $a^8$.

\smsubsection{Logarithms from observation and the history}\label{subsec:hist}

It remains to evaluate $\Bker_{\rm a}$ in Eqs.~\eqref{eq:obsfull} and \eqref{eq:potfull}. At $t_1=t$, Eq.~\eqref{eq:ImW} gives $\Bker_{\rm a}=0$ and $C(t)\partial_1\Bker_{\rm a}=\Rea W_2\,\Ima(W_k W_q)/2$. Hence
\begin{equation}\label{eq:obs}
 \begin{aligned}
\delta P_{{\rm obs},\mathrm a}
 &=\alpha(t)\int_{t_i}^t ds\,c_3(s)\Rea W_p(t,s)
\\ &\qquad\times\int_{\mathbf k}\Ima[W_k(t,s)W_q(t,s)] .
\end{aligned}
\end{equation}
The other part of the real kernel in Eq.~\eqref{eq:obs}, proportional to $\Ima W_p\,\Rea(W_kW_q)$, is the interference term in Eq.~\eqref{eq:square3} evaluated in Eq.~\eqref{eq:Jtail}.

The UV behavior of both integrals follows from the same relative-time integration. For later time $s$, earlier time $r$, and $k\gg p$,
\begin{equation}\label{eq:histW}
 W_k(s,r)W_q(s,r)
 =\frac{e^{-i(k+q)[\tau(s)-\tau(r)]}}
 {16a^2(s)A(s)a^2(r)A(r)kq}\big[1+O(k^{-1})\big].
\end{equation}
The phase derivative with respect to $r$ never vanishes. For a smooth amplitude $f(s,r)$ with vanishing initial endpoint, integration by parts yields
\begin{equation}\label{eq:endpoint}
 \begin{aligned}
&\int_{t_i}^s dr\, f(s,r)e^{-i(k+q)[\tau(s)-\tau(r)]}
\\ &\qquad=-\frac{ia(s)}{k+q}f(s,s)+O((k+q)^{-2}).
\end{aligned}
\end{equation}
Here $f$ includes the background and the external lines. The explicit $1/(kq)$ has been factored out. Equation~\eqref{eq:endpoint} sets the times equal only at the upper limit in $r$. The later time $s$ still ranges over the history. The leading imaginary part has a minus sign.

Combine $1/(k+q)$ with the internal mode normalizations. Changing variables as in Eq.~\eqref{eq:angular} gives
\begin{equation}\label{eq:anglehist}
\begin{aligned}
\left\langle\frac1{kq(k+q)}\right\rangle_\Omega
&=\frac1{2k^2p}\ln\frac{2k+p}{2k-p}\\
&=\frac1{2k^3}+\frac{p^2}{24k^5}+O(k^{-7}).
\end{aligned}
\end{equation}
The explicit finite-$p$ correction is $O(p^2/k^3)$ in the radial integrand. Subleading terms from Eq.~\eqref{eq:endpoint} are at most $O(k^{-2})$. Both are integrable, so
\begin{equation}\label{eq:histint}
 \left[\int_{\mathbf k}\frac{1}{16a^3 A^2 kq(k+q)}\right]_{\rm UV}
 =\frac{\Ilog}{64\pi^2a^3 A^2}.
\end{equation}
In Eq.~\eqref{eq:obs} the later time is $t$ and the external factor at coincidence is $P$. In Eq.~\eqref{eq:potfull} it is $2\Ima W\,\Rea W=F$, with a further factor of 2 from the ordered expression. Hence
\begin{equation}\label{eq:obslog}
 [\delta P_{{\rm obs},\mathrm a}]_{\rm UV}
 =-\left.\frac{\alpha c_3 P}{64\pi^2 a^3 A^2}\right|_t\Ilog
 =-\left.\frac{\alpha\dot Q P}{32\pi^2 A}\right|_t\Ilog,
\end{equation}
\begin{equation}\label{eq:histlog}
 \begin{aligned}
{}[\delta P_{{\rm pot},\mathrm a}]_{\rm UV}
 &=-2\Ilog\int_{t_i}^t ds\,\frac{c_3^2 F}{64\pi^2a^3 A^2}
\\ &=-\frac{\Ilog}{8\pi^2}\int_{t_i}^t ds\,a^3 F(\dot Q)^2 .
\end{aligned}
\end{equation}
The last two steps use $c_3=2C\dot Q$. The observation term is proportional to the tree spectrum. The divergence from the two time integrals has the form of a local potential insertion evaluated where the vertices coincide.
\smsection{From local sources to the external response}\label{sec:sum}
We now add the diagrams at finite $p$ to derive Eq.~\paper{6}. Transferring the time derivatives to the external modes reveals which terms disappear in the adiabatic soft limit.

\smsubsection{Quartic, coincident-vertex, and tadpole terms}

The two quartic diagrams in Eq.~\eqref{eq:4raw} sum to
\begin{equation}\label{eq:sum4}
 \begin{aligned}
\delta P_4&=2\int_{t_i}^{t}ds\,C\bigg[
 (\alpha^2-\dot\alpha)(N\mathcal T+FV+4KJ)\\
 &\quad+(\alpha^2+\dot\alpha)F\left(\frac{p^2}{a^2}\mathcal T+U\right)\bigg].
\end{aligned}
\end{equation}
Add the coincident endpoint \eqref{eq:diagTJ} and the tadpole remainder \eqref{eq:tadb}. The former cancels the terms proportional to $2C\alpha^2 N\mathcal T$ and $2C\alpha^2 F(V+U+p^2\mathcal T/a^2)$. The remaining $U,V$ enter only through $D=V-U$. Their common quartic divergence and the logarithm multiplying $\mathcal S_4$ therefore drop out. The residual contact term from the tadpole and linear counterterm cancels $8C\alpha^2KJ$ in the quartic diagram. All these cancellations precede any assignment of values to the radial integrals.

Denote the sum by $\delta P_{\rm loc}=\delta P_4+\delta P_{{\rm diag},\mathrm a}+\delta P_{\rm tad+b_1}$. The remaining terms are
\begin{equation}\label{eq:locraw}
 \begin{aligned}
 \delta P_{\rm loc}&\eqUV\int_{t_i}^{t}ds\,\Big\{
 -2C\dot\alpha \mathcal{T}(N-p^2F/a^2)-2C\dot\alpha FD\\ &\quad-8C\dot\alpha KJ\\
 &\quad-2C\alpha^2KJ+2C\alpha\dot\alpha(K\mathcal{T}+FJ)+\alpha c_3F\mathcal{T}\\
 &+\tfrac P2(\alpha^2J+\alpha\dot\alpha \mathcal{T})\Big\}.
 \end{aligned}
\end{equation}
The first term already fixes the relative weight of the external time and spatial derivatives. Differentiating the external product using Eq.~\eqref{eq:mode} gives
\begin{equation}\label{eq:Rext}
 \begin{aligned}
\dot F&=2K,\qquad
 \Rext(t,s)\equiv N-\frac{p^2}{a^2}F,\\
 \Rext&=\frac{\partial_s(CK)}{C}
 =\frac12[\ddot F+(3H+\alpha)\dot F].
\end{aligned}
\end{equation}
Dots here act on $s$ at fixed $t$. Apply Eqs.~\eqref{eq:Rext} and \eqref{eq:Ldiff} to the first two terms of Eq.~\eqref{eq:locraw}, respectively. Integrating once by parts gives
\begin{equation}\label{eq:locparts}
 \begin{aligned}
 &-2\int ds\,\dot\alpha \mathcal{T}\partial_s(CK)
\\ &\quad=-2[C\dot\alpha \mathcal{T}K]_{t_i}^t+\int ds\,C(2\ddot\alpha \mathcal{T}K+4\dot\alpha JK),\\
 &-2\int ds\,\dot\alpha F\partial_s(CJ)
\\ &\quad=-2[C\dot\alpha FJ]_{t_i}^t+\int ds\,C(2\ddot\alpha FJ+4\dot\alpha KJ).
 \end{aligned}
\end{equation}
Each integral contributes $4C\dot\alpha KJ$ to the integrand. Together they cancel the third term of Eq.~\eqref{eq:locraw}. Group the remaining derivatives as
\begin{equation}\label{eq:locgroups}
 \begin{aligned}
 2C(\ddot\alpha+\alpha\dot\alpha)(\mathcal{T}K+FJ)&=C(\ddot\alpha+\alpha\dot\alpha)\partial_s(\mathcal{T}F),\\
 -2C\alpha^2KJ&=-C\alpha^2J\dot F,\\
 \tfrac P2(\alpha^2J+\alpha\dot\alpha \mathcal{T})&=\tfrac P4\partial_s(\alpha^2\mathcal{T}).
 \end{aligned}
\end{equation}
Transfer the derivatives in the first two identities to the other factors. Equations~\eqref{eq:Qdot} and \eqref{eq:Sigma} imply
\begin{equation}\label{eq:Qdouble}
 \begin{aligned}
 \alpha c_3-\partial_s[C(\ddot\alpha+\alpha\dot\alpha)]&=-2C\ddot Q,\\
 \partial_s(C\alpha^2J)&=C(\alpha^2D+2\alpha\dot\alpha J)=C\alpha\Sigma .
 \end{aligned}
\end{equation}
With $F(t,t)=0$ and $K(t,t)=P/[4C(t)]$, this gives
\begin{equation}\label{eq:loc}
 \delta P_{\rm loc}\eqUV
 \left.P\mathcal{T}\left(\frac{\alpha^2}{4}-\frac{\dot\alpha}{2}\right)\right|_t
 +\int_{t_i}^t ds\,a^3F\left[-2A\ddot Q\,\mathcal{T}+\alpha b_1\right].
\end{equation}
The $-\dot\alpha/2$ at the upper limit comes from the first integral in Eq.~\eqref{eq:locparts}, and $\alpha^2/4$ from the last identity in Eq.~\eqref{eq:locgroups}. Keep both when adding the observation endpoints.

\smsubsection{Local source after the potential subtraction}

Let $\delta P^{(b)}$ include all loops and both potential vertices in Eq.~\eqref{eq:potct}. The quadratic insertion in Eq.~\eqref{eq:tadb} adds $-4b_2=-2\dot b_1$ to the local source. Adding the remaining cubic-pair terms to Eq.~\eqref{eq:loc} yields
\begin{equation}\label{eq:organized}
 \begin{aligned}
 \delta P^{(b)}\eqUV {}&
 \left.P\mathcal{T}\left(\frac{\alpha^2}{4}-\frac{\dot\alpha}{2}\right)\right|_t
 -\left.\frac{\alpha\dot Q P}{32\pi^2 A}\right|_t\Ilog
 \\ &+\int_{t_i}^t ds\,a^3F\,\mathscr S_{\rm bulk}
 +\mathcal D_1(t),\\
 \mathscr S_{\rm bulk}\eqUV {}&
 -2A\ddot Q\,\mathcal{T}+\alpha b_1-2\dot b_1-\frac{(\dot Q)^2}{8\pi^2}\Ilog .
 \end{aligned}
\end{equation}
The bulk source has no explicit $p$ dependence. To obtain its effect on the spectrum, convolve it with $F$ and combine the result with the two explicit time endpoints. We keep the contact term $\mathcal D_1(t)$ separate.

Using $b_1=A(\alpha D+2\dot\alpha J)$ and Eq.~\eqref{eq:tails}, define the quadratic and logarithmic coefficients
\begin{equation}\label{eq:Scoeff}
\begin{aligned}
\mathcal S_2&=\alpha[\dot\alpha+H(2H+\alpha)]+2\dot\alpha(2H+\alpha),\\
\mathcal S_{\log}&=\alpha\ddot Q
+[\alpha(3H-\alpha)+2\dot\alpha]\dot Q\\
&\quad-3\alpha(\dot\alpha+H\alpha)Q.
\end{aligned}
\end{equation}
Then
\begin{equation}\label{eq:buv}
 \begin{aligned}
 {}[b_1]_{\rm UV}&=-\frac{\mathcal S_2}{16\pi^2a^2}I_2+\frac{\mathcal S_{\log}}{32\pi^2}\Ilog,\\
 {}[b_2]_{\rm UV}&=-\frac{\dot{\mathcal S}_2-2H\mathcal S_2}{32\pi^2a^2}I_2+
 \frac{\dot{\mathcal S}_{\log}}{64\pi^2}\Ilog .
 \end{aligned}
\end{equation}
The term $-2H\mathcal S_2$ results from differentiating $k/a^2$ at fixed $k$. Substitution into Eq.~\eqref{eq:organized} gives
\begin{equation}\label{eq:bulk}
 [\mathscr S_{\rm bulk}]_{\rm UV}
 =\frac{\ell_2}{8\pi^2a^2}I_2+\frac{\ell_{\log}}{16\pi^2}\Ilog ,
\end{equation}
where
\begin{equation}\label{eq:ells}
 \begin{aligned}
 \ell_2&=-2\ddot Q+\dot{\mathcal S}_2-(2H+\alpha/2)\mathcal S_2,\\
 \ell_{\log}&=-2Q\ddot Q-2(\dot Q)^2-\dot{\mathcal S}_{\log}
                    +\frac{\alpha}{2}\mathcal S_{\log}.
 \end{aligned}
\end{equation}
The contribution $-2(\dot Q)^2$ from Eq.~\eqref{eq:histlog} combines with $-2Q\ddot Q$ to give $-2\partial_s(Q\dot Q)$. This derivative is needed to factorize the logarithmic coefficient below.

\smsubsection{Logarithmic endpoints and the adiabatic soft limit}\label{subsec:log}

The local logarithmic coefficient in Eq.~\eqref{eq:ells} is generally nonzero. To see how its effect disappears at leading soft order, isolate the time derivatives by writing
\begin{equation}\label{eq:hlog}
 X=Q\left(\frac{\alpha^2}{2}-\dot\alpha\right)-\alpha\dot Q
   =-\left(\partial_s-\frac{\alpha}{2}\right)(\alpha Q),\qquad
 h_{\log}=a^3X .
\end{equation}
Using $2\dot Q=\ddot\alpha+(3H+\alpha)\dot\alpha$ in the second relation in Eq.~\eqref{eq:Scoeff} gives
\begin{equation}\label{eq:SX}
 \begin{aligned}
 \mathcal S_{\log}+2Q\dot Q
 &=\partial_s^2(\alpha Q)+(3H-\alpha)\partial_s(\alpha Q)
     -(\dot\alpha+3H\alpha)\alpha Q\\
 &=-\left(\partial_s+3H-\frac{\alpha}{2}\right)X
     +(2H^2-Q)\alpha Q .
 \end{aligned}
\end{equation}
Act with $\partial_s-\alpha/2$. Differentiating $2H^2-Q$ on the right gives $-\alpha Q\dot Q$, which cancels the corresponding term from acting on $2Q\dot Q$ on the left. Hence
\begin{equation}\label{eq:factor}
 \begin{aligned}
 \ell_{\log}
 &=\left[\left(\partial_s-\frac\alpha2\right)
         \left(\partial_s+3H-\frac\alpha2\right)+2H^2-Q\right]X\\
 &=(\partial_s+3H)(\partial_s-\alpha)X .
 \end{aligned}
\end{equation}
The last step uses only the definition of $Q$. Multiplying by $a^3$ gives
\begin{equation}\label{eq:hlogid}
a^3\ell_{\log}=\partial_s[\dot h_{\log}-(3H+\alpha)h_{\log}] .
\end{equation}
This holds along the entire smooth trajectory.

The same integration by parts will handle both divergences. For any $h(s)$ with $h(t_i)=\dot h(t_i)=0$, integrate twice and use Eq.~\eqref{eq:Rext} to find
\begin{equation}\label{eq:transfer}
 \begin{aligned}
 \int_{t_i}^t ds\,F\,\partial_s[\dot h-(3H+\alpha)h]
 &=\left[F\dot h-\dot Fh-(3H+\alpha)Fh\right]_{t_i}^t\\
 &\quad+\int_{t_i}^t ds\,h[\ddot F+(3H+\alpha)\dot F]\\
 &=-\frac{P h(t)}{2C(t)}+2\int_{t_i}^t ds\,h\,\Rext .
 \end{aligned}
\end{equation}
Now set $h=h_{\log}$. The two explicit observation terms in Eq.~\eqref{eq:organized} contribute the logarithm
\begin{equation}\label{eq:epcancel}
 \frac{\Ilog}{16\pi^2}\frac{P}{A(t)}
 \left[Q\left(\frac{\alpha^2}{4}-\frac{\dot\alpha}{2}\right)
          -\frac{\alpha\dot Q}{2}\right]_t
 =\frac{\Ilog}{16\pi^2}\frac{P h_{\log}(t)}{2C(t)} .
\end{equation}
This cancels the upper limit in Eq.~\eqref{eq:transfer} for any finite $p$, leaving
\begin{equation}\label{eq:answerlog}
[\delta P^{(b)}(p,t)]_{\log}=
 \frac{\Ilog}{8\pi^2}\int_{t_i}^t ds\,h_{\log}(s)\,\Rext(t,s) .
\end{equation}

Each external line obeys the homogeneous mode equation. Their product satisfies Eq.~\eqref{eq:Rext}, which also contains the cross term from differentiating both lines. The time derivative cancels the explicit endpoint and leaves derivatives on the external lines. Thus even when $h_{\log}(t)=0$ on a final constant-$A$ interval, the convolution during the feature can be nonzero.

Only now take the adiabatic soft limit. For a growing adiabatic mode already outside the horizon before the feature~\cite{r47}, $\Rea W/P=1+O(p^2)$ and $2\Ima W=R_0(t,s)+O(p^2)$ on a fixed finite interval. Substituting the former into Eq.~\eqref{eq:mode} through order $p^2$ gives
\begin{equation}\label{eq:longW}
 \frac{\partial_s\Rea W}{P}
 =-\frac{p^2}{C(s)}\int_{-\infty}^s dr\,\frac{C(r)}{a(r)^2}+O(p^4).
\end{equation}
The lower limit follows from the Bunch--Davies solution in the initial constant-$A$ era. Equation~\eqref{eq:FKN} and $\partial_s R_0=1/(2C)$ give
\begin{equation}\label{eq:Rsoft}
 \begin{aligned}
\frac FP &=R_0(t,s)+O(p^2),\\
 \frac{\Rext}{P}&=-p^2\bigg[
  \frac{1}{2C(s)^2}\int_{-\infty}^s dr\,\frac{C(r)}{a(r)^2}
  +\frac{R_0(t,s)}{a(s)^2}\bigg]\\
 &\quad+O(p^4).
\end{aligned}
\end{equation}
Thus the $p^0$ term in Eq.~\eqref{eq:answerlog} divided by $P$ vanishes, as in Ref.~\cite{r32}. The $p^2$ coefficient probes the evolution of the external mode during the feature.

\smsubsection{Quadratic divergence and momentum boundary}\label{subsec:quad}

The quadratic coefficient in Eq.~\eqref{eq:ells} also contains a derivative of the form in Eq.~\eqref{eq:hlogid}. Expanding it gives
\begin{equation}\label{eq:ell2}
 \begin{aligned}
 \ell_2={}&-\dddot\alpha+(H+2\alpha)\ddot\alpha+2(\dot\alpha)^2
 -\frac32(\alpha+2H)^2\dot\alpha\\
 &-\frac H2\alpha(\alpha+2H)(\alpha+4H).
 \end{aligned}
\end{equation}
Put $h_2=a(\alpha^2/2-\dot\alpha)$. Then $\dot h_2-(3H+\alpha)h_2
=a[\alpha\dot\alpha-\ddot\alpha-(2H+\alpha)(\alpha^2/2-\dot\alpha)]$. Differentiate once more and compare with Eq.~\eqref{eq:ell2} term by term to obtain
\begin{equation}\label{eq:h2id}
 a\ell_2=-2Ha\mathcal S_2+\partial_s[\dot h_2-(3H+\alpha)h_2] .
\end{equation}
After factoring out $I_2/(8\pi^2)$, the quadratic observation term in Eq.~\eqref{eq:organized} is $Ph_2(t)/[2C(t)]$. It cancels the upper endpoint of Eq.~\eqref{eq:transfer}, leaving
\begin{equation}\label{eq:answer2}
[\delta P^{(b)}(p,t)]_2=\frac{I_2}{4\pi^2}\int_{t_i}^t ds\,
 \left[-Ha\mathcal S_2 F+h_2\left(N-\frac{p^2}{a^2}F\right)\right].
\end{equation}
The second term has the same kinetic response $\Rext$ as the logarithm. By Eq.~\eqref{eq:Rsoft} both start at order $p^2$ relative to $P$. The first term survives at order $p^0$.

To identify this first term, recall the loop-momentum boundary found in the leading adiabatic limit in Ref.~\cite{r32},
\begin{equation}\label{eq:old}
 \begin{aligned}
 \frac{\delta P^{(b)}_{\rm soft}}{P}
 &=2\int_{t_i}^t ds\,R_0(t,s)
 \left[\partial_s(C\alpha HK_{\partial k})+CH\dot\alpha K_{\partial k}\right],\\
 K_{\partial k}&=\frac{1}{2\pi^2}\int dk\,\partial_k[k^3L_{01}(k,s)] .
 \end{aligned}
\end{equation}
The $k^{-3}$ term in Eq.~\eqref{eq:L01} is independent of $k$ after multiplication by $k^3$. Therefore
\begin{equation}\label{eq:kbound}
 \begin{gathered}
(\partial_{\ln k}+3)L_{01}=-\frac{2H+\alpha}{4a^2Ak}+O(k^{-5}),\\
 {}[K_{\partial k}]_2=-\frac{2H+\alpha}{8\pi^2a^2 A}I_2,\qquad
 [K_{\partial k}]_{\log}=0 .
\end{gathered}
\end{equation}
Substitution into Eq.~\eqref{eq:old} and direct differentiation give
\begin{equation}\label{eq:kbound2}
 \begin{aligned}
 &\big[\partial_s(C\alpha HK_{\partial k})+CH\dot\alpha K_{\partial k}\big]_2
\\ &\quad=-\frac{HaI_2}{8\pi^2}\big[H\alpha(2H+\alpha)+(4H+3\alpha)\dot\alpha\big]\\
 &\quad=-\frac{Ha\mathcal S_2}{8\pi^2}I_2 .
 \end{aligned}
\end{equation}
For $F/P\to R_0$ and $\Rext/P\to0$, Eq.~\eqref{eq:answer2} divided by $P$ recovers the quadratic part of Eq.~\eqref{eq:old}. At finite $p$, the full $F$ replaces $P R_0$ and the kinetic response contributes as well.

\smsubsection{Complete radial ultraviolet expansion}\label{subsec:radial}

Define the radial integrand, including both the angular average and the measure, $\mathcal I^{(b)}(k;p,t)$ through $\delta P^{(b)}(p,t)=\int dk\,\mathcal I^{(b)}(k;p,t)$. Equations~\eqref{eq:contact}, \eqref{eq:answerlog}, and \eqref{eq:answer2} give, at fixed $p,t$,
\begin{equation}\label{eq:radial}
\begin{aligned}
\mathcal I^{(b)}(k;p,t)
={}&-\frac{Hk}{4\pi^2}\int_{t_i}^t ds\,a\mathcal S_2 F\\
&+\int_{t_i}^t ds\,\left(\frac{k\,h_2}{4\pi^2}
                         +\frac{h_{\log}}{8\pi^2 k}\right)\Rext\\
&+\frac{\alpha(t)^2}{256\pi^2 a(t)^4 A(t)^2}+O(k^{-2}) .
\end{aligned}
\end{equation}
In both time integrals the background is evaluated at $s$. The contact term depends only on $t$. With the radial measure the difference in Eq.~\eqref{eq:angularcancel} is $O(k^{-3})$. The terms in Eq.~\eqref{eq:Jtail} and subleading terms of Eq.~\eqref{eq:endpoint} are at most $O(k^{-2})$. Subtracting the $k$, constant, and $1/k$ terms leaves an absolutely convergent UV integral.

At any finite $p$ the $k^3$ and $k^2$ coefficients cancel. Both terms multiplying $\Rext$ drop out at leading soft order, where $\Rext/P\to0$. The logarithm identifies the kinetic operator. The quadratic terms also determine how the divergence splits between its bulk response and the momentum boundary.

The two time integrals reproduce Eq.~\paper{6} with $h=I_2 h_2/(8\pi^2)+\Ilog h_{\log}/(16\pi^2)$. The constant radial term gives Eq.~\paper{9}.
\smsection{Kinetic renormalization and the flat-slice calculation}\label{sec:match}
The direct subtraction in Sec.~\sect{D.1} leaves $B_\pi$. In Secs.~\sect{D.2} and \sect{D.3} we use the same one-point condition in both sets of variables to isolate the role of the background. Sections~\sect{D.4} and \sect{D.5} then match the two separately centered descriptions, including the finite normalization and the difference between $B_\pi$ and $B_\phi/\Pi^2$.

\smsubsection{Bulk subtraction at fixed clock definition}\label{subsec:direct}

The quadratic and logarithmic terms in the second integral of Eq.~\eqref{eq:radial} multiply $N-p^2F/a^2$. Their time and spatial derivatives have precisely the relative weight of the free clock action. Keeping $\pi$ and $A(t)$ fixed, take
\begin{equation}\label{eq:ct}
 \begin{aligned}
S_{\rm ct}&=\int dt\,d^3x\,a^3\bigg\{b_1\pi+\frac{\dot b_1}{2}\pi^2\\
 &\qquad+\delta A\left[\dot\pi^2-\frac{(\partial_i\pi)^2}{a^2}\right]\bigg\},\\
 b_1&=A(\alpha D+2\dot\alpha J) .
\end{aligned}
\end{equation}
The kinetic counterterm is already of one-loop order and starts at $\pi^2$, so it leaves the one-loop mean unchanged. Varying the kinetic coefficient in Eq.~\eqref{eq:ham} gives
\begin{equation}\label{eq:kinins}
 \begin{aligned}
 \delta H_{\rm kin}
 &=\int d^3x\,[-a^3\delta A\,\dot\pi^2+a\delta A(\partial_i\pi)^2],\\
 \delta P_{\rm kin}
 &=-4\int_{t_i}^t ds\,a^3\delta A\left(N-\frac{p^2}{a^2}F\right).
 \end{aligned}
\end{equation}
Comparing the insertion with Eq.~\eqref{eq:answerlog} yields
\begin{equation}\label{eq:dAlog}
[\delta A]_{\log}
 =\frac{\Ilog}{32\pi^2}\left[Q\left(\frac{\alpha^2}{2}-\dot\alpha\right)-\alpha\dot Q\right] .
\end{equation}
To retain the momentum boundary of the soft-limit calculation, choose the quadratic divergence of the same counterterm to cancel the second term of Eq.~\eqref{eq:answer2},
\begin{equation}\label{eq:dA2}
[\delta A]_2=\frac{I_2}{16\pi^2a^2}
                  \left(\frac{\alpha^2}{2}-\dot\alpha\right) .
\end{equation}
The two subtractions together give $h/(2a^3)$ in the notation of the Letter. A single kinetic operator removes both bulk divergences without introducing a new sound speed parameter.

Then $[\delta P^{(b)}+\delta P_{\rm kin}]_{\log}=0$. Equation~\eqref{eq:kbound2} identifies the remaining quadratic divergence,
\begin{equation}\label{eq:boundary}
\begin{aligned}
B_\pi(p,t)&\equiv[\delta P^{(b)}+\delta P_{\rm kin}]_2\\
 &=-\frac{H I_2}{4\pi^2}\int_{t_i}^t ds\,a\mathcal S_2 F\\
 &=2\int_{t_i}^t ds\,F(p;t,s)\\
 &\quad\times\big[\partial_s(C\alpha HK_{\partial k})+CH\dot\alpha K_{\partial k}\big]_2 .
\end{aligned}
\end{equation}
This is $B_\pi$ in Eq.~\paper{A3}. Since the integral extends over the feature, $B_\pi$ can survive even when $\alpha(t)=0$ at observation.

The time endpoint canceled in Eq.~\eqref{eq:epcancel}. Here the boundary is in momentum space, where $k^3L_{01}$ grows as $k^2$ [Eq.~\eqref{eq:kbound}]. We treat it in the same prescription as the loop, counterterms, and Ward identities~\cite{r32,r29}, including the motion of any regulator boundary. For example, in the separate-universe picture a physical cutoff changes the comoving domain with the local long mode~\cite{b22}.

A finite change of $\delta A$ leaves the mean in Eq.~\eqref{eq:bcoeff} unchanged but affects the spectrum in Eq.~\eqref{eq:kinins}. To see what fixes this freedom, we first impose the clock mean condition on flat slices.

\smsubsection{Imposing the clock mean condition on flat slices}\label{subsec:flat}

Observe during a smooth interval of constant $A$ after the feature. The relevant derivatives in Eq.~\eqref{eq:clock} then vanish, and $\delta\phi(t)=\Pi(t)\pi(t)$ at the external insertions. An isolated zero of $\alpha(t)$ is insufficient, since the cubic term can still contain $\dot\alpha(t)$. Inside the loop we keep the full evolution.

Let $m$ denote the one-loop mean of the canonical fluctuation on the clock background. With a common regulator and before any separate subtraction in the field redefinition, Eq.~\eqref{eq:clock} gives~\cite{r37,r32}
\begin{equation}\label{eq:mean}
 \langle\delta\phi\rangle_{\rm 1L}
 =\Pi\langle\pi\rangle_{\rm 1L}+\frac{\Pi\alpha}{4}\mathcal{T} .
\end{equation}
The clock condition $\langle\pi\rangle=0$ thus implies
\begin{equation}\label{eq:m}
 m(s)\equiv\left.\langle\delta\phi(s)\rangle_{\rm 1L}\right|_{\langle\pi\rangle=0}
 =\frac{\Pi\alpha}{4}\mathcal{T},\qquad
 [m]_{\log}=\frac{\alpha Q}{32\pi^2\Pi}\Ilog .
\end{equation}
The variance $\mathcal T$ contains both quadratic and logarithmic divergences. Even if $m(t)=0$ at observation, a nonzero and generally divergent mean during the feature still enters the evolution of the two-point function.

Express the same potential counterterm as $a^3[B_1\delta\phi+B_2(\delta\phi)^2]$. Equation~\eqref{eq:clock} gives
\begin{equation}\label{eq:flatct}
 B_1=\frac{b_1}{\Pi},\qquad
 \Pi^2 B_2=b_2-\frac{\alpha b_1}{4},\qquad
 B_2=\frac{\dot B_1}{2\Pi}.
\end{equation}
The last equality follows by differentiating a single function along a monotonic trajectory. Its first derivative along the whole trajectory fixes the second.

One can obtain Eq.~\eqref{eq:m} independently from the flat-slice one-point equation. Differentiate the background equation in Eq.~\eqref{eq:phi-action} and use $d/d\bar\phi=\Pi^{-1}d/ds$ to find
\begin{equation}\label{eq:Vderivs}
 \vph''=2H^2-Q,\qquad \vph'''=-\frac{\dot Q}{\Pi},\qquad
 \vph''''=-\frac{\ddot Q-\alpha\dot Q/2}{\Pi^2}.
\end{equation}
Primes now denote field derivatives. The flat-slice free mode is $\Pi u_k$, with coincident variance $\Pi^2\mathcal T$. Since $(\partial_s^2+3H\partial_s+\vph'')\Pi=0$, any function $f$ obeys
\[
 (\partial_s^2+3H\partial_s+\vph'')(\Pi f)
 =\frac{\Pi}{C}\partial_s(C\dot f).
\]
For $f=\alpha\mathcal T/4$, use $\dot{\mathcal T}=2J$ and $\partial_s(CJ)=CD$ to obtain
\begin{equation}\label{eq:meaneom}
 \begin{aligned}
 (\partial_s^2+3H\partial_s+\vph'')\frac{\Pi\alpha \mathcal{T}}{4}
 &=\frac{\Pi}{4C}\partial_s[C(\dot\alpha \mathcal{T}+2\alpha J)]\\
 &=\frac{\Pi}{2}(\dot Q\,\mathcal{T}+\alpha D+2\dot\alpha J)\\
 &=B_1-\frac12\vph'''\Pi^2 \mathcal{T} .
 \end{aligned}
\end{equation}
The right-hand side is the source from the linear counterterm and the cubic tadpole. The response and its derivative both vanish in the initial constant-$A$ interval. Thus Eq.~\eqref{eq:m} solves the same initial-value problem.

\smsubsection{Four flat-slice contributions and the velocity shift}

Divide the flat-slice two-point function by $\Pi(t)^2$ to use the external normalization of the clock. The propagator is $\Pi(t_1)\Pi(t_2)W_k(t_1,t_2)$, so each internal cubic vertex carries
\begin{equation}\label{eq:phi33}
 a^3\Pi^3\vph'''=-2C\dot Q=-c_3 .
\end{equation}
The cubic pair reproduces the history integral in Eq.~\eqref{eq:potfull} with the logarithm in Eq.~\eqref{eq:histlog}. The other three insertions all multiply $a^3 F$ in the time integral. Their coefficients add up before the adiabatic expansion to
\begin{equation}\label{eq:flatidentity}
 \begin{aligned}
 &\Pi^4\vph''''\mathcal{T}+2\Pi^2\vph'''m-4\Pi^2 B_2
\\ &\quad=-2A(\ddot Q-\alpha\dot Q/2)\mathcal{T}-A\alpha\dot Q\,\mathcal{T}-4b_2+\alpha b_1\\
 &\quad=-2A\ddot Q\,\mathcal{T}+\alpha b_1-2\dot b_1 .
 \end{aligned}
\end{equation}
The three terms are the quartic graph, a one-point insertion at a cubic vertex, and the quadratic potential counterterm. The one-point insertion cancels the $\alpha\dot Q\,\mathcal T$ part of the quartic graph. The last line of Eq.~\eqref{eq:flatidentity} thus reproduces the bulk source in Eq.~\eqref{eq:organized} apart from the history term. The explicit endpoints of Eq.~\eqref{eq:organized} vanish in the final constant-$A$ interval.

This identity fixes both divergent orders. The quadratic parts of $\mathcal T$ and $b_1$ in Eq.~\eqref{eq:flatidentity} give $\ell_2 I_2/(8\pi^2a^2)$. The cubic history has no quadratic divergence, so the flat-slice result reproduces both terms of Eq.~\eqref{eq:answer2}. At logarithmic order we must add Eq.~\eqref{eq:histlog}.

Table~\ref{tab:phi} lists the logarithmic coefficients multiplying $a^3 F\,\Ilog/(16\pi^2)$ inside the integral. It also shows the result of centering the canonical fluctuation independently.
\begin{table}[tb]
 \centering
 \caption{Local logarithms on flat slices. The middle column uses the potential counterterm obtained from the clock condition. The last column uses the canonical zero-mean condition. Both columns include the same quartic graph and cubic pair.}
 \label{tab:phi}
 \renewcommand{\arraystretch}{1.35}
 \begin{tabular}{@{}lcc@{}}
 \toprule
 Insertion & $\langle\pi\rangle=0$, $m=\Pi\alpha\mathcal T/4$ & $\langle\delta\phi\rangle=0$\\
 \midrule
 Quartic & $-2Q\ddot Q+\alpha Q\dot Q$ & $-2Q\ddot Q+\alpha Q\dot Q$\\
 Cubic pair & $-2(\dot Q)^2$ & $-2(\dot Q)^2$\\
 One-point insertion & $-\alpha Q\dot Q$ & $0$\\
 $B_2(\delta\phi)^2$ & $-\dot{\mathcal S}_{\log}+\alpha\mathcal S_{\log}/2$ &
 $2(\dot Q)^2+2Q\ddot Q-\alpha Q\dot Q$\\
 \midrule
 Sum & $\ell_{\log}$ & $0$\\
 \bottomrule
 \end{tabular}
\end{table}

For the last column the source on the right of Eq.~\eqref{eq:meaneom} must vanish. Denoting these counterterms by a superscript $(\phi)$ gives
\begin{equation}\label{eq:bphi}
 \begin{gathered}
b_1^{(\phi)}=\Pi B_1^{(\phi)}
 =\frac12\Pi^3\vph'''\mathcal{T}=-A\dot Q\,\mathcal{T},\\
 {}[b_1^{(\phi)}]_{\log}=-\frac{Q\dot Q}{16\pi^2}\Ilog.
\end{gathered}
\end{equation}
The quadratic counterterm follows from $-4\Pi^2 B_2^{(\phi)}=-2\dot b_1^{(\phi)}+\alpha b_1^{(\phi)}$. Its logarithm cancels those of the quartic graph and cubic pair in Table~\ref{tab:phi}. The quartic vertex has one coincident contraction. The logarithmic tail of the cubic pair samples the external lines only at coincidence. A single potential absorbs the local logarithms, as in canonical one-loop renormalization~\cite{r7,r28,r29,r30}.

The two columns differ in the background they select. The mean clock follows $\bar\phi(s)$, whereas the mean inflaton follows $\bar\phi(s)+m(s)$ by Eq.~\eqref{eq:m}. Because $\delta\phi=\Pi\pi$ at linear order, the coefficient $A=\Pi^2/2$ of $\dot\pi^2$ measures the squared slope of the trajectory. A constant separation would leave it unchanged.

During the feature $m$ generally varies. Returning to the clock background changes the velocity from $\Pi+\dot m$ to $\Pi$. The kinetic coefficient changes by $-\Pi\dot m$ at one loop. To compare with Eqs.~\eqref{eq:dAlog} and \eqref{eq:dA2}, use Eq.~\eqref{eq:L00} to write the radial integrand of the mean difference,
\[
 \frac{k^2}{2\pi^2}\frac{\Pi\alpha}{4}|u_k|^2
 =\frac{\alpha}{32\pi^2\Pi}
   \left(\frac{2k}{a^2}+\frac{Q}{k}\right)+O(k^{-3}).
\]
Differentiate this integrand at fixed $k$, using $\dot\Pi/\Pi=\alpha/2$. Then
\begin{equation}\label{eq:physical}
\begin{aligned}
 &-\Pi\,\partial_s\!\left[\frac{\alpha}{32\pi^2\Pi}
     \left(\frac{2k}{a^2}+\frac{Q}{k}\right)\right]
\\ &\quad=\frac{k}{16\pi^2a^2}\left(\frac{\alpha^2}{2}-\dot\alpha\right)
   +\partial_k\!\left(\frac{H\alpha k^2}{16\pi^2a^2}\right)\\
 &\quad\quad+\frac{1}{32\pi^2 k}
 \left[Q\left(\frac{\alpha^2}{2}-\dot\alpha\right)-\alpha\dot Q\right].
\end{aligned}
\end{equation}
The $1/k$ term reproduces Eq.~\eqref{eq:dAlog}. Of the two terms proportional to $k$, the first reproduces Eq.~\eqref{eq:dA2}. The other comes from $\partial_s(a^{-2})=-2Ha^{-2}$ and is written as a total momentum derivative. Section~\sect{D.5} identifies its insertion with the negative of the boundary difference.

The potential counterterm obeys Eq.~\eqref{eq:flatct} along the trajectory. A kinetic counterterm starts at second order in the fluctuations and is absent from the one-loop mean equation. To use the velocity change to fix the fluctuation normalization, we still have to match clock readings.

\smsubsection{Finite matching from canonical normalization}\label{subsec:map}

We now start with the canonical field and construct a clock with zero mean. The change of variables acts on both the action and the external operators~\cite{r37,r44,r43}. For a massless spectator field, including backreaction likewise makes the subleading infrared logarithm from graviton loops independent of the metric parametrization~\cite{b18}.

Let $\pi_c$ be the clock obtained by inverting Eq.~\eqref{eq:clock} in the canonical zero-mean prescription. Retaining the common regulator,
\begin{equation}\label{eq:inverse}
\begin{aligned}
\pi_c&=\frac{\delta\phi}{\Pi}
-\frac{\alpha}{4}\left(\frac{\delta\phi}{\Pi}\right)^2
\\ &\quad+\frac{\alpha^2-\dot\alpha}{12}
\left(\frac{\delta\phi}{\Pi}\right)^3+\cdots,\\
\langle\pi_c\rangle_{\rm 1L}&=-\frac{\alpha}{4}\mathcal{T}.
\end{aligned}
\end{equation}
To the required order, relate it to a second clock $\pi_R$ of zero mean by
\begin{equation}\label{eq:shift}
\pi_c=\pi_R-\delta t(t)-\delta z(t)\pi_R
+O(\hbar\pi_R^2,\hbar^2),
\qquad \delta t,\delta z=O(\hbar).
\end{equation}
The condition $\langle\pi_R\rangle=0$ fixes $\delta t=\alpha\mathcal T/4$. To find $\delta z$, which multiplies a field of zero mean, we turn to the action.

Substituting Eq.~\eqref{eq:shift} in Eq.~\eqref{eq:dec} through quadratic order gives
\begin{equation}\label{eq:deltaS}
\begin{aligned}
\Delta S_{\rm dec}
=\int dt\,d^3x\,a^3\bigg\{&
(-\dot A\,\delta t-2A\delta z)
\left[\dot\pi_R^2-\frac{(\nabla\pi_R)^2}{a^2}\right]\\
&-2A\dot{\delta t}\,\dot\pi_R
-2(\dot A\,\dot{\delta t}+A\dot{\delta z})
\pi_R\dot\pi_R\bigg\}.
\end{aligned}
\end{equation}
The kinetic shift is therefore
\begin{equation}\label{eq:Amap}
\delta A_{\rm map}=-\dot A\,\delta t-2A\delta z.
\end{equation}
Integrating the terms linear in $\dot\pi_R$ in Eq.~\eqref{eq:deltaS} by parts gives the potential shifts
\begin{equation}\label{eq:db}
\begin{aligned}
\Delta b_1
&=\frac{2}{a^3}\partial_t(C\dot{\delta t}),\\
\Delta b_2
&=\frac1{a^3}\partial_t
\left[a^3(\dot A\,\dot{\delta t}+A\dot{\delta z})\right].
\end{aligned}
\end{equation}
The first relation follows independently from the difference of one-point equations. Equations~\eqref{eq:meaneom} and \eqref{eq:bphi} give
\begin{equation}\label{eq:dbproof}
 \frac{2}{a^3}\partial_t(C\dot{\delta t})
 =A\dot Q\,\mathcal{T}+A\alpha D+2A\dot\alpha J=b_1-b_1^{(\phi)} .
\end{equation}
The dependence of both potential counterterms on $t+\pi$ relates their linear and quadratic coefficients, so
\begin{equation}\label{eq:normal}
\Delta b_2-\frac12\dot{\Delta b}_1
=(\partial_t+3H)
\left[A(\dot{\delta z}-\ddot{\delta t})\right]=0.
\end{equation}
Match the field normalizations and their time derivatives in the initial constant-$A$ era. The homogeneous solution then vanishes and $\delta z=\dot{\delta t}$. Since $\Pi\delta t=m$, Eq.~\eqref{eq:Amap} reduces to
\[
 \delta A_{\rm map}
 =-\dot A\,\delta t-2A\dot{\delta t}
 =-\Pi\,\partial_t(\Pi\delta t)=-\Pi\dot m .
\]
This is the velocity shift in Eq.~\paper{8a}. To the order needed here the result takes the compact form $\pi_c=\pi_R-\delta t(t+\pi_R)$. The integrations by parts also give a time boundary,
\begin{equation}\label{eq:mapend}
-\left[\int d^3x\,a^3
\left\{2A\dot{\delta t}\,\pi_R
+\partial_t(A\dot{\delta t})\,\pi_R^2\right\}
\right]_{t_i}^{t}.
\end{equation}
The same $\delta t$ fixes this term at the initial and final endpoints of the closed time path.

For a canonical kinetic coefficient $Z/2$, the velocity shift gives $\delta A_{\rm fin}=A(Z-1)+\Pi\,\delta\Pi_{\rm fin}$ at one loop [Eq.~\paper{B4}]. We take $\langle\delta\phi_R\rangle=0$ and $Z=1$. With the same state and infrared prescription in both descriptions, define the finite variance by local subtraction at scale $\mu$,
\begin{equation}\label{eq:TR}
\mathcal{T}_R(t;\mu)
=\frac{\langle[(\delta\phi_R)^2]_\mu\rangle}{2A(t)},
\qquad \mathcal{T}=\mathcal{T}_{\rm sub}+\mathcal{T}_R.
\end{equation}
Inserting this variance into Eq.~\eqref{eq:Amap} gives
\begin{equation}\label{eq:finiteA}
\begin{aligned}
\delta t_{\rm fin}&=\frac{\alpha}{4}\mathcal{T}_R,\\
\delta A_{\rm map,fin}
&=-\dot A\,\delta t_{\rm fin}-2A\dot{\delta t}_{\rm fin}\\
&=-\frac A2
\left[\left(\dot\alpha+\frac{\alpha^2}{2}\right)\mathcal{T}_R
+\alpha\dot{\mathcal{T}}_R\right]\\
&=\frac14\left[
\left(\frac{\alpha^2}{2}-\dot\alpha\right)
\langle[(\delta\phi_R)^2]_\mu\rangle
-\alpha\,\partial_t\langle[(\delta\phi_R)^2]_\mu\rangle
\right].
\end{aligned}
\end{equation}
Thus the modes and the subtraction at $\mu$ fix $\mathcal T_R$, while the canonical normalization fixes the remaining freedom in $\delta A_{\rm fin}$.

The same change of clock also acts at each insertion. Equations~\eqref{eq:clock} and \eqref{eq:shift} give
\begin{equation}\label{eq:operator}
 \begin{aligned}
 \delta\phi_R={}&\bigg[
 \Pi\pi_R+\frac{\dot\Pi}{2}\pi_R^2+\frac{\ddot\Pi}{6}\pi_R^3
\\ &\quad-\Pi\delta t-\partial_t(\Pi\delta t)\pi_R
 \bigg]_{\rm matched}\\
 &+O(\pi_R^4,\hbar\pi_R^2,\hbar^2).
 \end{aligned}
\end{equation}
The bracket denotes matching in that common prescription. The explicit linear coefficient is $\Pi[1+\delta A_{\rm map,fin}/(2A)]$, and the constant term is $-\Pi\delta t_{\rm fin}$. Consequently
\begin{equation}\label{eq:meanmatch}
\langle\delta\phi_R\rangle
=\Pi\langle\pi_R\rangle+\frac{\Pi\alpha}{4}\mathcal{T}_R
-\Pi\delta t_{\rm fin}=0.
\end{equation}
The two means are compatible after conversion. Here $\delta A_{\rm map,fin}$ is $\delta A_{\rm fin}$ of Eq.~\paper{B4} at $Z=1$. The same conversion fixes the potential shifts in Eq.~\eqref{eq:db} and the endpoint in Eq.~\eqref{eq:mapend}. Subtracting this matched operator divided by $\Pi$ from $\pi_R$ gives Eq.~\paper{D1}.

\smsubsection{Spectrum difference and the two momentum boundaries}

The velocity prescription and the direct bulk subtraction obey, by Eq.~\eqref{eq:physical},
\begin{equation}\label{eq:map2}
 [\delta A_{\rm map}]_{\log}=[\delta A]_{\log},\qquad
 [\delta A_{\rm map}]_2-[\delta A]_2=\frac{H\alpha}{8\pi^2a^2}I_2 .
\end{equation}
For example, on an exactly flat potential in ideal ultra-slow roll, $\alpha=-6H$, $Q=2H^2$, and $\dot Q=0$. The coefficients of $I_2$ are $3H^2/(8\pi^2a^2)$ for the velocity prescription and $9H^2/(8\pi^2a^2)$ for direct bulk subtraction. Equations~\eqref{eq:dAlog} and \eqref{eq:finiteA} also give
\begin{equation}\label{eq:usr}
 [\delta A]_{\log}=\frac{9H^4}{8\pi^2}\Ilog,\qquad
 \delta A_{\rm map,fin}=-9AH^2\mathcal{T}_R+3AH\dot{\mathcal{T}}_R .
\end{equation}
Across the transitions the terms in $\dot Q$ contribute as well.

To compare spectra, take the initial and observation times in constant-$A$ intervals. Impose zero mean separately on each variable and add only its potential counterterm. Write the corrections as $\delta P^{(b)}$ and $\delta P_{\delta\phi}^{(B)}$, dividing the latter by $\Pi(t)^2$ to match the external normalization.

We can now compute $B_\phi(p,t)=[\delta P_{\delta\phi}^{(B)}(p,t)]_2$ independently. The tadpole insertion vanishes and the cubic pair is only logarithmically divergent. Equations~\eqref{eq:Vderivs} and \eqref{eq:bphi} give the sum of the quartic and potential terms,
\begin{equation}\label{eq:flat2}
 \Pi^4\vph''''\mathcal{T}-2\dot b_1^{(\phi)}+\alpha b_1^{(\phi)}
 =2A\dot Q(\dot{\mathcal{T}}+\alpha \mathcal{T}).
\end{equation}
In $[\mathcal T]_2$ the derivative of $1/A$ cancels $\alpha\mathcal T$. Using $[\dot{\mathcal T}+\alpha\mathcal T]_2=-2H[\mathcal T]_2$ gives
\begin{equation}\label{eq:maprem2}
 \frac{B_\phi(p,t)}{\Pi(t)^2}
 =-\frac{H I_2}{2\pi^2}\int_{t_i}^t ds\,a\dot Q F .
\end{equation}
The radial factor $k/a^2=\partial_k[k^2/(2a^2)]$ leaves only the momentum boundaries.

Subtracting Eq.~\eqref{eq:maprem2} from Eq.~\eqref{eq:boundary} gives a coefficient of $F$ proportional to $a(2\dot Q-\mathcal S_2)$. From Eqs.~\eqref{eq:Qdot} and \eqref{eq:Scoeff},
\begin{equation}\label{eq:shift2}
 a(2\dot Q-\mathcal S_2)=
 \partial_s[\partial_s(a\alpha)-(3H+\alpha)a\alpha] .
\end{equation}
Taking $h=a\alpha$ in Eq.~\eqref{eq:transfer} makes both endpoints vanish, yielding
\begin{equation}\label{eq:maprem}
 \begin{aligned}
 B_\pi-\frac{B_\phi}{\Pi(t)^2}
 &=\frac{H I_2}{4\pi^2}\int_{t_i}^t ds\,a(2\dot Q-\mathcal S_2)F\\
 &=\frac{H I_2}{2\pi^2}\int_{t_i}^t ds\,a\alpha\Rext .
 \end{aligned}
\end{equation}
Inserting the quadratic difference in Eq.~\eqref{eq:map2} through Eq.~\eqref{eq:kinins} cancels exactly this boundary difference. Neither boundary contains a logarithm and the canonical potential has removed the bulk logarithm. Thus with only the potential counterterms the two spectra differ by
\begin{equation}\label{eq:specdiff}
 \begin{aligned}
&\left[\delta P^{(b)}(p,t)-\frac{\delta P_{\delta\phi}^{(B)}(p,t)}{\Pi(t)^2}\right]_{2,\log}
\\ &\quad=4\int_{t_i}^t ds\,a^3[\delta A_{\rm map}]_{2,\log}
 \left(N-\frac{p^2}{a^2}F\right).
\end{aligned}
\end{equation}
The subscripts $2,\log$ compare the two radial coefficients separately. Direct bulk subtraction leaves $B_\pi$, while matching the velocities leaves $B_\phi/\Pi(t)^2$. The total derivative in Eq.~\eqref{eq:physical} accounts for their difference. At an observation time with $\alpha(t)\ne0$, the last line of Eq.~\eqref{eq:maprem} also contains the endpoint $-H I_2\alpha(t)P(p,t)/[8\pi^2a(t)^2 A(t)]$ and the insertions transform according to Eq.~\eqref{eq:operator}.
\smsection{What the soft limit constrains}\label{sec:soft}

The UV expansion and the adiabatic soft limit both give $p/k\to0$. In the first, $k$ grows at fixed $p$, so the external mode can still evolve during the feature. In the second, $p$ tends to zero at fixed $k$, and a mode that froze before the feature acts as an adiabatic dilation. This distinction explains why Sec.~\sect{C.3} finds a kinetic response at order $p^2$.

Dilation symmetry and soft consistency relations constrain the effect of this long mode on short modes~\cite{r47,r56,r58,r59,r60,r61}. In single-clock models they enter arguments for conservation at loop order~\cite{r62,r63,r64}. Related results include bounds on late-time growth~\cite{r46} and a symmetry argument for long tensor modes~\cite{fGW}. Soft theorems, path integrals, and nonlinear analyses identify cancellations during transient departures from slow roll~\cite{r13,r22,r23,r24,r25,r26}. The separate-universe and soft curvature EFT approaches relate these cancellations to locality and the coupling of long and short modes~\cite{r14,r15,r65,r66}.

In comoving gauge the sum over diagrams can reduce to a loop-momentum derivative~\cite{r25}. Ward identities and mode equations give related constraints in flat gauge~\cite{r29,r67}. The nonlinear clock map connects these results to the Goldstone diagrams~\cite{r32}. Reference~\cite{r68} studies the cancellation of superhorizon time dependence including all loop scales, the nonlinear curvature relation, and boundary terms. In Eq.~\paper{6} the bulk integral divided by $P$ vanishes at order $p^0$. Its $p^2$ term includes a quadratic divergence, a structure also found in a large-$|\eta|$ expansion~\cite{b46}.

When short modes are enhanced, the size of the finite correction becomes important for perturbative control~\cite{r18,kyA,kyB,ngC,b50}. The effect on the large-scale spectrum has been studied for a variety of backgrounds and subtractions~\cite{r3,r4,r5,r6,r9,r13,r18,r22,r23,r27,r21,r33,r16,r17,r19,r20}. With a common state, normalization, and subtractions, the two descriptions yield the same canonical spectrum [Eq.~\eqref{eq:centerpower}]. Its late-time value can retain a finite loop correction from the feature.
\smsection{Diagram selection and small features}\label{sec:hierarchy}

We separate two approximations used in Ref.~\cite{r36}. In its notation $\epsilon=-\dot H/H^2$, $\eta=\dot\epsilon/(H\epsilon)$, and $\eta_2=\dot\eta/(H\eta)$. We retain the time dependence of $M_{\rm Pl}^2\epsilon H^2$ in the decoupling limit. The derivative hierarchy in their Eq.~(2.9), $\eta_2\gg\eta$, selects the quartic vertex of order $\epsilon\eta\eta_2$ in their local UV analysis and omits the cubic pairs of order $\epsilon\eta^2$. Their examples of resonant and sharp features also use an expansion in feature amplitude. For resonant features and perturbative control see Refs.~\cite{r40,r57,b3}.

Set $c_s=1$. At leading order $A=M_{\rm Pl}^2 H^2\epsilon$, $\alpha=H\eta$, and $\dot\alpha=H^2\eta\eta_2$. Convert their Eq.~(3.3) from the dimensionless spectrum to $P$ and use $d\tau=ds/a$ and $\pi_p'=a\dot\pi_p$. Their external product is the complex conjugate of our $W_p^2$ and its derivative combinations, reversing the sign of the imaginary part. With the coincident logarithm of Eq.~\eqref{eq:tails}, their retained response becomes
\begin{equation}\label{eq:hierarchy}
\begin{aligned}
&-2\int ds\,a^3 A\dot\alpha\,[\mathcal T]_{\log}
       \left(N-\frac{p^2}{a^2}F\right)\\
&\qquad=-\frac{I_{\log}}{8\pi^2}
\int ds\,a^3 Q\dot\alpha\left(N-\frac{p^2}{a^2}F\right).
\end{aligned}
\end{equation}
Equation~\eqref{eq:hierarchy} reproduces the $-Q\dot\alpha$ term multiplying the logarithm in Eq.~\paper{6}. For a smooth feature of fixed shape and amplitude proportional to $\rho$, $\alpha=O(\rho)$, $Q=2H^2+O(\rho)$, and $\dot Q=O(\rho)$. Both coefficients then reduce to $-2H^2\dot\alpha$ at first order. The full result includes $Q\alpha^2/2-\alpha\dot Q$ as well. Its size depends on the higher derivatives of the feature, which the hierarchy $\eta_2\gg\eta$ leaves unconstrained.

For example, on a flat potential in ideal ultra-slow roll, $\alpha=-6H$, $\dot\alpha=\dot Q=0$, and $Q=2H^2$. The derivative hierarchy fails. The retained term vanishes, while the full coefficient gives $h_{\log}/a^3=36H^4$, hence $[\delta A]_{\log}=9H^4\Ilog/(8\pi^2)$. Its contribution to the spectrum still requires convolution with the external response.
\smsection{Equal time, late time, and finite-time recovery}\label{sec:window}
The same pair of high-frequency modes controls both the equal-time singularity and the dependence on time resolution. We trace this pair through the late-time limit and then reconstruct the canonical spectrum at finite time from the unequal-time clock correlators.
\smsubsection{Canonical response and the field-space test}\label{subsec:hessian}

The history integral in Eq.~\eqref{eq:Jamp} has a direct interpretation in the canonical description. Write $T$ for the observation time and retain the clock background of Eq.~\paper{9a}. At $p>0$ the homogeneous tadpole source drops out. Dividing the canonical second-order equation by $\Pi$ and using Eq.~\eqref{eq:Vderivs} gives
\begin{equation}\label{eq:chi2eom}
 \left[\partial_s^2+(3H+\alpha)\partial_s+\frac{p^2}{a^2}\right]
 \frac{\delta\phi_{2,\mathbf p}}{\Pi}
 =\frac{\dot Q}{2}(\pi_1^2)_{\mathbf p}.
\end{equation}
The retarded kernel is $-4C(s)\Ima W_p(T,s)\Theta(T-s)$. Equation~\eqref{eq:Qdot} gives Eq.~\paper{C1}. The two-positive-frequency amplitude is exactly $-\mathcal J_{\mathbf k}$. Its interference with the local square is integrable by Eq.~\eqref{eq:Jtail}, scaling as $k^2\times k^{-3}\times k^{-1}=k^{-2}$ with the radial measure. The local square paired with itself instead gives $k^2\times k^{-2}=1$.

The remaining singularity depends only on the quadratic part of the field redefinition at observation. At fixed time the canonical fluctuation is an arc-length coordinate. For a real local operator $\mathcal O$ without spacetime derivatives, apply $\partial_{\delta\phi}=[2A(t+\pi)]^{-1/2}\partial_\pi$ twice to obtain
\begin{equation}\label{eq:gmetric}
 \frac{\partial^2\mathcal O}{\partial(\delta\phi)^2}
 =g^{\pi\pi}\left(\mathcal O_{,\pi\pi}-\Gamma^\pi_{\pi\pi}\mathcal O_{,\pi}\right).
\end{equation}
At the background point this Hessian fixes the coefficient of the leading singularity. If it vanishes in a neighborhood, integrating twice gives the affine form below Eq.~\paper{10}. For $r>0$ the spatial transform of $1/k$ is $1/(2\pi^2r^2)$. Thus the free kernel $1/(4a^2Ak)$ gives $1/(8\pi^2 a^2 A r^2)$. Squaring it and including both cross contractions yields Eq.~\paper{10}. For $\mathcal O=\pi$, the momentum-space expression is
\begin{equation}\label{eq:gcontact}
 \begin{aligned}
&2\left(\frac{\alpha}{4}\right)^2
 \int\frac{\dd^3 k}{(2\pi)^3}\frac{1}{4a^2Ak}\,
 \frac{1}{4a^2A|\mathbf p-\mathbf k|}
 \\ &\quad\sim \frac{\alpha^2}{256\pi^2 a^4 A^2}\int^\infty\dd k .
\end{aligned}
\end{equation}
The coefficient agrees with Eq.~\eqref{eq:contact}. Spatial averaging restricts the external momentum but permits arbitrarily large, nearly opposite internal momenta. Averaging the two times independently suppresses the sum of their positive frequencies while retaining spatial coincidence.

\smsubsection{Late-time bounds for the averaged clock spectrum}\label{subsec:windowlate}

We now follow all terms in the one-loop spectrum as the background approaches constant velocity. Center each variable on its own background and set $\chi=\delta\phi_R/\Pi$, $\Delta_n=\pi_n-\chi_n$. Equation~\eqref{eq:operator} gives $\Delta_1=0$ and
\begin{equation}\label{eq:delta23}
 \begin{aligned}
 \Delta_2&=-\frac{\alpha}{4}\big([\pi_1^2]_R-\mathcal T_R\big),\\
 \Delta_3&=-\frac{\delta A_{\rm fin}}{2A}\pi_1
 -\frac{\alpha}{4}[\pi_1\pi_2+\pi_2\pi_1]_R
 \\ &\quad-\left(\frac{\dot\alpha}{12}+\frac{\alpha^2}{24}\right)[\pi_1^3]_R .
 \end{aligned}
\end{equation}
The subscript counts free fluctuations. A one-loop counterterm times a linear field counts as third order. Coincident products in brackets use the subtraction in Sec.~\sect{D.4}. Let $\langle XY\rangle_f$ be the connected correlator at $\mathbf p,-\mathbf p$ after averaging each insertion as in Eq.~\paper{11}, with the momentum delta function removed. Substituting $\pi_n=\chi_n+\Delta_n$ gives
\begin{equation}\label{eq:splitwin}
 \begin{aligned}
 P_{\pi,f,R}^{(1)}
 &=\langle\pi_2\pi_2\rangle_f+2\Rea\langle\pi_1\pi_3\rangle_f\\
 &=P_{\chi,f}^{(1)}
 +2\Rea\big(\langle\chi_2\Delta_2\rangle_f+\langle\chi_1\Delta_3\rangle_f\big)
 \\ &\quad+\langle\Delta_2\Delta_2\rangle_f .
 \end{aligned}
\end{equation}
Only the last term has a local square at each end without retarded propagation. The two cross contractions give Eq.~\paper{D3}. Take $q\simeq k$ and $u_k\simeq e^{-ik\tau}/(2a\sqrt{Ak})$. Extending this leading high-frequency term over $0<k<\infty$ defines $D_f$ in Eq.~\paper{12}. It isolates the narrow-window singularity from the full convolution. In conformal time the transform acts on the real function $f_\sigma\alpha/(a A)$. Positive frequencies give half the full norm. With $\dd k=\dd(2k)/2$, Parseval gives the second line of Eq.~\paper{12}.

\emph{Conversion at both insertions.---}Fix the earlier history, state, and comoving infrared prescription. Place the window entirely on the linear potential of Eq.~\paper{13}. Write $a=a(T)$, $a_*=a(t_*)$, and $u=s-T$. Keeping the variation across the window gives
\begin{equation}\label{eq:dfexact}
 \begin{aligned}
D_f(T)&=\frac{9H^2[\Pi(T)-\Pi_\infty]^2}{32\pi a^3}
 \int\dd u\,\frac{f_\sigma(u)^2 e^{-9Hu}}{\Pi(T+u)^6}
\\ &=O(a^{-9}/\sigma).
\end{aligned}
\end{equation}
Set $u=\sigma z$. Odd powers integrate to zero for a symmetric window. When $\Pi(t_*)\ne\Pi_\infty$ the relative error of the narrow-window approximation in Eq.~\paper{14} is $O((H\sigma)^2)$ at late times. For the full Eq.~\paper{D3} use the final canonical positive-frequency mode $H(1+ik\tau)e^{-ik\tau}/\sqrt{2k^3}$. For $k\gg p$, two integrations by parts in the sum-frequency phase bound the radial integrand by a constant times
\begin{equation}\label{eq:twobound}
 a^{-6}\left(\frac{H^4}{k^4}+\frac{H^2}{a^2k^2}+\frac{1}{a^4}\right)
 (1+k\sigma/a)^{-4}.
\end{equation}
The negative-frequency part excited by a smooth feature decays rapidly at high frequency. With the fixed comoving infrared cutoff, the low-momentum part is bounded after factoring out the two powers of $\alpha$. The first two terms in parentheses in Eq.~\eqref{eq:twobound} are integrable at large $k$. The effective range of the last is $k\lesssim a/\sigma$. Together they give $O(a^{-6})+O(a^{-9}/\sigma)$.

\emph{Conversion at one insertion.---}Insert $\pi_2=\chi_2+\Delta_2$ into Eq.~\eqref{eq:delta23}. The terms containing $\chi_2$ combine into the tree bispectrum of $\chi$ times $-\alpha/4$ and the exchanged contribution. The cubic vertex is active only at earlier times. Integration by parts in the sum of the two high frequencies bounds the bispectrum contribution after factoring out $\alpha$. The long-wavelength variance grows at most as $\int^{aH}\dd k/k$. With $\dot\alpha=-3H\alpha-\alpha^2/2$ and Eq.~\paper{B4}, the one-insertion terms are $O(a^{-3}[1+\ln(a/a_*)])$.

Of the two free solutions in the final era, one freezes and the other decays (Sec.~\sect{G.4}). At fixed width Eq.~\eqref{eq:splitwin} therefore tends to the frozen spectrum of $\chi$, including the contribution from the earlier feature. In the opposite order, at fixed $T$ with $\alpha(T)\ne0$, Eq.~\eqref{eq:dfexact} gives a positive coefficient of $1/\sigma$. This yields Eq.~\paper{15}.

\smsubsection{Matching both insertions and the interaction source}\label{subsec:matching}

At finite $T$ we first convert each field, $\chi_n=\pi_n-\Delta_n$, at its own time. This gives the averaged spectrum $P_{\chi,f}^{(1)}=P_{\pi,f,R}^{(1)}+C_{\pi,f}^{(1)}$. By Eq.~\eqref{eq:splitwin}, $C_{\pi,f}^{(1)}$ is minus the sum of the one- and two-insertion terms.

To evaluate this correction entirely from the clock, define $K_{XY}(p;s,s')=\langle X_{\mathbf p}(s)Y_{-\mathbf p}(s')\rangle'_c$, with the prime stripping the momentum delta function. For $X=[\pi_R^m]_R$ and $Y=[\pi_R^n]_R$ write $K_{mn}$. Equation~\eqref{eq:operator} gives
\begin{equation}\label{eq:cmatch}
 \begin{aligned}
C_{\pi,f}^{(1)}={}&\int\dd s\,\dd s'\,f_\sigma(s-T)f_\sigma(s'-T)\\
 &\times\left[K_{\chi\chi}^{(1)}-K_{11}^{(1)}\right],\\
 K_{\chi\chi}^{(1)}-K_{11}^{(1)}
 ={}&\left[\frac{\delta A_{\rm fin}(s)}{2A(s)}+
 \frac{\delta A_{\rm fin}(s')}{2A(s')}\right]K_{11}^{(0)}\\
 &+\frac{\alpha(s)}4 K_{21}^{\rm tree}+\frac{\alpha(s')}4 K_{12}^{\rm tree}\\
 &+\frac{\alpha(s)\alpha(s')}{16}K_{22}^{\rm Gauss}\\
 &+\left(\frac{\dot\alpha(s)}{12}+\frac{\alpha(s)^2}{24}\right)K_{31}^{\rm Gauss}\\
 &+\left(\frac{\dot\alpha(s')}{12}+\frac{\alpha(s')^2}{24}\right)K_{13}^{\rm Gauss}.
\end{aligned}
\end{equation}
Here Eq.~\paper{B4} fixes $\delta A_{\rm fin}$. The three-field terms use the tree bispectrum and the four-field terms use all free pairings, including self-contractions. In units of $\alpha(s)\alpha(s')[K_{11}^{(0)}]^2/16$, the clock spectrum, the two mixed three-field terms, and the pair of squares have contact weights $2,-2,-2,2$. The square of the kernel denotes a product in position space and hence a convolution in momentum. Their sum cancels $D_f$ at the level of the two-time integrand, as in Eq.~\paper{9b}.

To propagate fields inside the window to $T$, we also need the source $\mathcal S$ in the equation for $\chi$. Dividing the canonical equation by $\Pi$ gives the linear operator on the left of Eq.~\eqref{eq:chi2eom}. With $V_R=\vph$ and Eq.~\eqref{eq:Vderivs}, the source through cubic order is
\begin{equation}\label{eq:sourcechi}
\begin{aligned}
\mathcal S&=-\frac{\Pi}{2}V_R'''[\chi^2]_R
            -\frac{\Pi^2}{6}V_R''''[\chi^3]_R
            +\mathcal S_{\rm ct}\\
&=\frac{\dot Q}{2}[\pi_R^2]_R
   +\frac{\ddot Q+\alpha\dot Q}{6}[\pi_R^3]_R
   +\mathcal S_{\rm ct,matched}.
\end{aligned}
\end{equation}
The second line uses $\chi^2=\pi_R^2+\alpha\pi_R^3/2+\cdots$. Before allocating subtractions the potential counterterm contributes $-\delta V_\phi'/\Pi-\delta V_\phi''\chi$. Subtract the pieces already assigned to the composite operators. The remaining constant and linear terms define $\mathcal S_{\rm ct,matched}$. The source correlators are therefore
\begin{equation}\label{eq:sourcekernels}
 \begin{aligned}
 K_{\chi\mathcal S}^{(1)}={}&\frac{\dot Q(s')}{2}
 \left(K_{12}^{\rm tree}+\frac{\alpha(s)}4 K_{22}^{\rm Gauss}\right)
\\ &+\frac{(\ddot Q+\alpha\dot Q)(s')}{6}K_{13}^{\rm Gauss}
 +K_{\chi\mathcal S_{\rm ct,matched}}^{(1)},\\
 K_{\mathcal S\mathcal S}^{(1)}={}&\frac{\dot Q(s)\dot Q(s')}{4}K_{22}^{\rm Gauss}.
 \end{aligned}
\end{equation}
The counterterm contribution involves only known coefficients times the free kernel. Thus both source correlators require only lower-order clock correlators.

\smsubsection{Evolution across the window and recovery at its center}\label{subsec:propagation}

Even a free oscillating mode can differ from its time average. Let $U(T,s)$ propagate the field and its velocity from $s$ to $T$ by the homogeneous equation in Eq.~\eqref{eq:chi2eom}, with $U(s,s)$ the identity. Add the response to the source and average the result over the starting time $s$ with $f(s)=f_\sigma(s-T)$. This gives
\begin{equation}\label{eq:propchi}
 \begin{aligned}
\chi_{\mathbf p}(T)&=\int\dd s\,f(s)\bigg[
 U_{11}(T,s)\chi_{\mathbf p}(s)
 +U_{12}(T,s)\dot\chi_{\mathbf p}(s)\\
 &\qquad+\int_s^T\dd r\,U_{12}(T,r)\mathcal S_{\mathbf p}(r)\bigg].
\end{aligned}
\end{equation}
The bracket equals $\chi_{\mathbf p}(T)$ for every $s$. Integrate the velocity term by parts. The window vanishes at both ends. Reverse the order in the source term, reversing the orientation for $s>T$. Then
\begin{equation}\label{eq:winweights}
\begin{aligned}
\chi_{\mathbf p}(T)&=\int ds\,\big[w(s)\chi_{\mathbf p}(s)+v(s)\mathcal S_{\mathbf p}(s)\big],\\
w(s)&=f(s)U_{11}(T,s)-\partial_s[f(s)U_{12}(T,s)],\\
v(s)&=U_{12}(T,s)\left[\int_{-\infty}^s dr\,f(r)-\Theta(s-T)\right].
\end{aligned}
\end{equation}
Both weights depend only on the background, $p$, and the window. Apply this identity to both insertions. Interchanging them complex conjugates the kernel. Subtract the propagated spectrum from the direct average and retain the one-loop part,
\begin{equation}\label{eq:winbias}
\begin{aligned}
W_{\chi,f}^{(1)}&=\int ds\,ds'\,\Rea\Big\{
 \big[f(s)f(s')-w(s)w(s')\big]K_{\chi\chi}^{(1)}\\
 &\qquad-2w(s)v(s')K_{\chi\mathcal S}^{(1)}
 -v(s)v(s')K_{\mathcal S\mathcal S}^{(1)}\Big\}.
\end{aligned}
\end{equation}
Equations~\eqref{eq:cmatch} and \eqref{eq:sourcekernels} give the required unequal-time kernels. Since $U_{12}(T,T)=0$, $v$ is continuous at $T$ with only a jump in its first derivative. Its Fourier transform falls as the inverse frequency squared, ensuring integrability of the high-frequency tail of the two-source term. Removing the evolution across the window gives
\begin{equation}\label{eq:centerpower}
 \frac{P_{\delta\phi,R}^{(1)}(p,T)}{\Pi(T)^2}
 =P_{\pi,f,R}^{(1)}(p,T)+C_{\pi,f}^{(1)}(p,T)-W_{\chi,f}^{(1)}(p,T).
\end{equation}
All inputs in Eq.~\eqref{eq:centerpower} are available from the clock calculation. For example, adding the difference in Eq.~\eqref{eq:cmatch} to $K_{11}^{(1)}$ supplies $K_{\chi\chi}^{(1)}$ in Eq.~\eqref{eq:winbias}. This uses the unequal-time clock two-point function through one loop, the tree three-point function, free contractions, and the matched coefficients.

The weights $f,w,v$ sample these correlations at pairs of times throughout the window. Equation~\eqref{eq:propchi} gives the same field at $T$ from each starting time, so the spectrum recovered with any normalized window is the same.

\emph{Source-free final interval at constant velocity.---}Here $\chi=\pi$ and Eq.~\eqref{eq:winbias} retains only its first term. For an even window with second moment $\sigma^2$, expand the field about $T$ and use $\ddot\chi_{\mathbf p}=-3H\dot\chi_{\mathbf p}-p^2\chi_{\mathbf p}/a^2$. Then
\begin{equation}\label{eq:narrowbias}
\begin{aligned}
W_{\chi,f}^{(1)}(p,T)&=-\sigma^2\bigg[\frac{3H}{2}\,\partial_TP_\chi^{(1)}(p,T)\\
 &\qquad+\frac{p^2}{a(T)^2}P_\chi^{(1)}(p,T)\bigg]+O(\sigma^4).
\end{aligned}
\end{equation}
To isolate the nondecaying mode let $x=p/[a(T)H]$. The two solutions are $\cos x+x\sin x$ and $\sin x-x\cos x$. Solving for the coefficient of the first from the field and velocity gives
\begin{equation}\label{eq:growing}
\pi_{\mathbf p}^{(+)}
=\frac{\sin x}{x}\pi_{\mathbf p}(T)
+\frac{\sin x-x\cos x}{Hx^3}\dot\pi_{\mathbf p}(T).
\end{equation}
The projection removes the second solution. Projecting before any normalized average in this source-free interval gives a window-independent $P_{++}$. At finite time the full spectrum also contains both branches and their interference. Equation~\eqref{eq:winbias} retains these terms.
\smsection{Numerical spectra from the canonical field}\label{sec:num}
We derive the finite integrand for Figs.~\pfig{scan}{2} and \pfig{sharp}{3}. We first isolate the momentum boundary and the initial data, then combine the local and two-vertex terms before integration. Here $N$ counts $e$-folds, $s=\Pi/H$ is the field displacement per $e$-fold, and $\tau,\tau'$ denote conformal times. We use the linear curvature conversion in Eq.~\paper{E2}.
\smsubsection{The one-point condition and the soft boundary}\label{subsec:numsource}

Work on flat slices with the background of Eq.~\paper{E1}. Then
$\partial_N\ln s=\eta/2$. Differentiating the background equation gives
\begin{equation}\label{eq:nummass}
 \frac{V_R''}{H^2}=-\frac12\partial_N\eta-\frac32\eta-\frac14\eta^2,
 \qquad \partial_N V_R''=sV_R'''.
\end{equation}
The same trajectory therefore determines the mass in the mode equation and the cubic vertex. In this section $v_k$ denotes the free mode of $\zeta_n$, so the canonical mode is $-sv_k$. Define
\begin{equation}\label{eq:numvertex}
 \begin{gathered}
I=\int_{\mathbf k}|v_k|^2,\qquad
 \langle\delta\phi_1^2\rangle=s^2 I,\\
 \lambda_\tau=-a^4s^3V_R''',\qquad
 \int_{\mathbf k}=\int\frac{\dd^3k}{(2\pi)^3}.
\end{gathered}
\end{equation}
The coefficient of $\zeta_n^3$ in the interaction Hamiltonian density is $\lambda_\tau/3!$. Retain the same regulator for all coincident contractions.

Impose $\langle\delta\phi\rangle=0$, so $\delta V_\phi'=-V_R'''s^2 I/2$. Differentiating along the trajectory with $s^{-1}\partial_N$ cancels the $V_R''''$ part of the quartic graph against the corresponding quadratic counterterm. The remaining local coefficient is
\begin{equation}\label{eq:numlocal}
 \begin{aligned}
a^4s^2\big(V_R''''s^2 I+2\delta V_\phi''\big)
 &=-a^4s V_R'''\partial_N(s^2 I)
\\ &=\lambda_\tau(\partial_N+\eta) I .
\end{aligned}
\end{equation}

To combine this with the cubic pair, first derive the response of a single mode. Write $w_k=-s v_k$ and define
\begin{equation}\label{eq:numoperator}
 \begin{gathered}
\mathcal L_k=\partial_N^2+3\partial_N+\frac{k^2}{a^2H^2}
                 +\frac{V_R''}{H^2},
 \\ \mathcal D=\partial_N+k\partial_k+\frac32 .
\end{gathered}
\end{equation}
Since $(\partial_N+k\partial_k)[k/(aH)]=0$, applying $\mathcal D$ to $\mathcal L_k w_k=0$ gives $\mathcal L_k(\mathcal D w_k)=-sV_R'''w_k/H^2$. Write $U_k(\tau,\tau')=v_k(\tau)v_k^*(\tau')$. The Wronskian fixes the retarded solution,
\begin{equation}\label{eq:numret}
 \mathcal D w_k(\tau)
 =2s(\tau)\int_{\tau_i}^\tau\dd\tau'\,
          \lambda_{\tau'} \Ima U_k(\tau,\tau')\,v_k(\tau')+h_{i,k}(\tau).
\end{equation}
The initial surface determines the homogeneous solution $h_{i,k}$. Multiply by $w_k^*(\tau)$, take twice the real part, and divide by $s^2$. With $2\Rea U_k\Ima U_k=\Ima(U_k^2)$, this gives
\begin{equation}\label{eq:nummode}
\begin{aligned}
 (\partial_N+\eta)|v_k(\tau)|^2
 &=-2\int_{\tau_i}^{\tau}\dd\tau'\,\lambda_{\tau'}
       \Ima[U_k(\tau,\tau')^2]\\
 &\quad -(k\partial_k+3)|v_k(\tau)|^2+\mathcal E_{i,k}(\tau).
\end{aligned}
\end{equation}
Here $\mathcal E_{i,k}=2\Rea(w_k^*h_{i,k})/s^2$. Differentiate mode by mode and then perform the radial integral. The last two terms give
\begin{equation}\label{eq:numib}
 \begin{gathered}
I_B^{\rm formal}(\tau)=-\frac{1}{2\pi^2}
     \int_{k_{\rm IR}}^\infty\dd k\,\partial_k\big[k^3|v_k(\tau)|^2\big],
 \\ \mathcal E_i=\int_{\mathbf k}\mathcal E_{i,k}.
\end{gathered}
\end{equation}
Since $k^3|v_k|^2\simeq k^2/(2a^2s^2)$ at large $k$, the total derivative still carries a quadratic divergence. For Figs.~\pfig{scan}{2} and \pfig{sharp}{3} we provisionally set $I_B^{\rm ren}(\tau)=0$ and independently take $\mathcal E_i^{\rm ren}(\tau)=0$. Both choices in \pend{E} are independent of the zero-mean condition.

\smsubsection{Ordered time integral at finite momentum}\label{subsec:numkernel}

Write $E_\tau=U_p(\tau_f,\tau)$. The two internal lines carry total momentum $\mathbf p$. Define
\begin{equation}\label{eq:numbubble}
 \begin{aligned}
\mathcal B_p(\tau,\tau')&=\int_{\mathbf k} U_k(\tau,\tau')U_{|\mathbf p-\mathbf k|}(\tau,\tau'),
 \\
 \mathcal B_0(\tau,\tau')&=\int_{\mathbf k}U_k(\tau,\tau')^2 .
\end{aligned}
\end{equation}
We set the lower limit on each internal momentum to $k_{\rm IR}=10^{-8}k_{\rm in}$. The momentum integral of the first term on the right of Eq.~\eqref{eq:nummode} gives $\mathcal B_0$. The subscript 0 labels the net momentum of the internal pair. The external mode still carries $p$.

For two ordered cubic vertices (subscript $33$), the external lines supply $2\Ima E_\tau$. The second imaginary part comes from the earlier external line and the internal pair. The quartic graph (subscript $4$) and quadratic counterterm have one insertion, with external factor $\Ima(E_\tau^2)$. On the domain $\tau_i<\tau'<\tau<\tau_f$,
\begin{equation}\label{eq:numdiagram}
\begin{aligned}
 \Delta P_{33}(p)&=4\int_{\tau>\tau'}\dd\tau\,\dd\tau'\,
 \lambda_\tau\lambda_{\tau'}\Ima E_\tau\,\Ima(E_{\tau'}\mathcal B_p),\\
 \Delta P_{4+\mathrm{ct}}(p)&=\int_{\tau_i}^{\tau_f}\dd\tau\,
 \lambda_\tau\Ima(E_\tau^2)(\partial_N+\eta)I .
\end{aligned}
\end{equation}
Substitute Eq.~\eqref{eq:nummode} into the second expression. Nonzero boundary and homogeneous contributions would add
\[
\int\dd\tau\,\lambda_\tau\Ima(E_\tau^2)
  (I_B^{\rm ren}+\mathcal E_i^{\rm ren}) .
\]
With the choices in Sec.~\sect{H.1}, the sum becomes
\begin{equation}\label{eq:numfinite}
 \begin{aligned}
\Delta P_{\zeta_n}(p)
 &=4\int_{\tau>\tau'}\dd\tau\,\dd\tau'\,
 \lambda_\tau\lambda_{\tau'}\,\Ima E_\tau\,
\\ &\quad\times\Ima\!\left[E_{\tau'}\mathcal B_p-\Rea(E_\tau)\mathcal B_0\right].
\end{aligned}
\end{equation}
The bracket equals $E_{\tau'}(\mathcal B_p-\mathcal B_0)+[E_{\tau'}-\Rea(E_\tau)]\mathcal B_0$. The first term measures the effect of unequal internal momenta. The second contains external evolution and the commutator. Both contribute at finite $p$. At leading soft order for a frozen adiabatic mode, $E_{\tau'}=\Rea E_\tau$ and $\mathcal B_p=\mathcal B_0$ at fixed loop momentum. Multiplication by $p^3/(2\pi^2)$ gives the plotted $\Delta\mathcal P$.

The source $I_B$ and the spectral contribution $B_\phi$ occur at different stages. For the constant final velocity of Eq.~\paper{B3}, $v_p=-Hu_p$ with $u_p$ the clock mode. Then $\Ima(E_\tau^2)=H^4F$. Extract the coefficient of $k/(8\pi^2)$ in the radial integrand of Eq.~\eqref{eq:numib} and use $\dd\tau=\dd t/a$ to find
\begin{equation}\label{eq:numedge}
 \begin{aligned}
&\frac{1}{H^2}\int\dd\tau\,\lambda_\tau\Ima(E_\tau^2)
        \left[-\frac{4}{a^2s^2}\right]
\\ &\quad=4H\int\dd t\,a\Pi V_R''' F
 =-4H\int\dd t\,a\dot Q F .
\end{aligned}
\end{equation}
The factor $1/H^2$ converts the linear curvature spectrum to $P_{\delta\phi}/\Pi^2$. Since $Q=2H^2-V_R''$, this gives the quadratic coefficient in the first line of Eq.~\paper{B3}. The clock boundary $B_\pi$ also contains the momentum-dependent difference in its second line.

To see the local logarithm cancel, route the internal momenta symmetrically as $\boldsymbol\ell\pm\mathbf p/2$. The leading amplitudes of the two high-frequency lines cancel $\ell^2$ in the measure. Integrating the common phase $e^{-2i\ell(\tau-\tau')}$ first over the earlier time $\tau'$ yields $1/(2i\ell)$ at the upper limit. Thus
\begin{equation}\label{eq:numuv}
 \Ima\!\left[\frac{E_\tau-\Rea E_\tau}{2i\ell}\right]=0 .
\end{equation}
The cancellation holds at each $\tau$. A finite initial time leaves an oscillatory lower endpoint with phase $e^{-2i\ell(\tau-\tau_i)}$. We subtract its large-momentum expansion and add back the integral of the subtraction. The homogeneous choice of Sec.~\sect{H.1} therefore leaves this initial oscillation intact.

\smsubsection{Transition widths, integration, and comparison}\label{subsec:numgrid}

\emph{Transition widths.---}%
Substituting Eq.~\paper{E1} into Eq.~\eqref{eq:nummass} gives
\begin{equation}\label{eq:numshape}
 \frac{V_R''}{H^2}=
 \frac{3\big[(6\beta+3)e^{-6\beta N}+(3-8\beta)e^{8\beta(N-2.198)}\big]}
      {\big[1+e^{-6\beta N}+e^{8\beta(N-2.198)}\big]^2}.
\end{equation}
As $\beta$ increases, the positive and negative peaks in $V_R''$ concentrate near the transition centers. The tree spectrum follows from the mode equation with this mass. Each vertex in Eq.~\eqref{eq:numfinite} also contains $V_R'''=(H/\Pi)\partial_N V_R''$. We recompute both the free modes and the loop for each width.

\begin{table*}[tb]
\centering
\caption{Representative momenta for Figs.~\pfig{scan}{2} and \pfig{sharp}{3}. The sum includes the sign of the loop correction. Values in the final column use unrounded spectra at the same momentum.}\label{tab:num}
\renewcommand{\arraystretch}{1.12}
\begin{tabular*}{.98\linewidth}{@{\extracolsep{\fill}}rrrrrr@{}}
\toprule
$\beta$ & $p/k_{\rm in}$ & $\mathcal P_0$ & $\Delta\mathcal P$ & $\mathcal P_0+\Delta\mathcal P$ & $\Delta\mathcal P/\mathcal P_0$\\
\midrule
$4$ & $0.020$ & $1.253\times10^{-9}$ & $-1.058\times10^{-11}$ & $1.242\times10^{-9}$ & $-0.00845$\\
$4$ & $0.030$ & $5.002\times10^{-10}$ & $2.219\times10^{-11}$ & $5.224\times10^{-10}$ & $0.0444$\\
$4$ & $0.04189$ & $2.623\times10^{-12}$ & $1.749\times10^{-10}$ & $1.775\times10^{-10}$ & $66.66$\\
$4$ & $3.1459$ & $1.078\times10^{-2}$ & $9.156\times10^{-4}$ & $1.169\times10^{-2}$ & $0.08497$\\
$4$ & $20$ & $4.770\times10^{-3}$ & $4.600\times10^{-3}$ & $9.370\times10^{-3}$ & $0.9645$\\
$4$ & $20.5$ & $4.590\times10^{-3}$ & $4.665\times10^{-3}$ & $9.255\times10^{-3}$ & $1.016$\\
\midrule
$1$ & $22$ & $2.469\times10^{-3}$ & $8.538\times10^{-5}$ & $2.554\times10^{-3}$ & $0.03459$\\
$2$ & $22$ & $3.517\times10^{-3}$ & $7.377\times10^{-4}$ & $4.255\times10^{-3}$ & $0.2097$\\
$4$ & $22$ & $3.951\times10^{-3}$ & $4.756\times10^{-3}$ & $8.707\times10^{-3}$ & $1.204$\\
\bottomrule
\end{tabular*}
\end{table*}

\emph{Integration and sampling.---}%
We initialize each free mode during early slow roll, when $-k\tau\ge60$, $N\le-2$, and both $|V_R''|/H^2$ and $|\eta|$ are below $10^{-9}$. The initial data are $\sqrt{2k^3}\,\delta\phi_k/H=(1+ik\tau)e^{-ik\tau}$ and its derivative. The interaction integrals start at $N_i=-1.5$ for $\beta=1,2$ and $N_i=-0.75$ for $\beta=4$. We retain the contribution from this endpoint, with the vacuum fixed at the earlier time.

At each value of the later vertex time we combine the two terms in Eq.~\eqref{eq:numfinite} on a common grid, then integrate over the earlier time in segments. We sample angles and radii more densely where either internal line becomes soft. We compare four- and eight-point Gaussian quadrature on each radial segment, append the analytic high-momentum tail, and restore the oscillatory initial term.

For Fig.~\pfig{scan}{2}, 81 momenta at $\beta=4$ cover $10^{-4}\le p/k_{\rm in}\le40$. For 21 of these we integrate directly from the specified infrared limit. For the remaining 60 we add the shell needed to shift the original lower limit $b$ to $k_{\rm IR}$. With measure $\dd\ln k$, the constant, quadratic, and cubic terms of the soft expansion have weights $\ln(b/k_{\rm IR})$, $(b^2-k_{\rm IR}^2)/2$, and $(b^3-k_{\rm IR}^3)/3$, respectively. At six overlapping points the largest absolute difference from direct integration in $\Delta\mathcal P/\mathcal P_0$ is below $8\times10^{-9}$.

Figure~\pfig{sharp}{3} uses 16 of these points in $14\le p/k_{\rm in}\le28$, with ten direct integrations each at $\beta=1,2$. In all three cases independent integration of the canonical mode equation reproduces the tabulated tree spectrum to relative accuracy better than $10^{-6}$.

\emph{Comparisons at fixed momentum.---}%
In Fig.~\pfig{scan}{2} the vertical coordinate is $\operatorname{arsinh}[\mathcal P/(2\times10^{-13})]$, with ticks labeled by the spectrum itself. We interpolate the transformed signed correction in $\ln p$ with a shape-preserving cubic, invert the transform, and add the tree spectrum. Figure~\pfig{sharp}{3} connects the loop samples in linear coordinates. The last three rows of Table~\ref{tab:num} compare the three widths at a single momentum.

Near the short-scale loop peak at $\beta=4$, the correction reaches $120\%$ of the tree value at $p/k_{\rm in}=22$. The much larger ratio at $p/k_{\rm in}=0.04189$ comes from the deep minimum in the tree spectrum, where the absolute correction is just $1.75\times10^{-10}$.

We repeated the calculation at $p/k_{\rm in}=22$ with $N_i=-1.5$ for all three widths. We extended the radial integration to $\ell/k_{\rm in}=12000$ before matching the tail, limited the earlier vertex step to $\Delta N=0.018$, and compared six- and eight-point quadrature on each later-time segment. The ratios $0.03458632$, $0.20973582$, and $1.20361571$ differ from the unrounded entries by less than $5\times10^{-5}$. Moving the starting time from $-1.5$ to $-2$ for $\beta=1,2$ with the original quadrature, and from $-0.75$ to $-1.5$ for $\beta=4$ with the refined quadrature, changes each ratio by less than $5\times10^{-9}$.
\end{document}